\documentclass[pra,reprint,amsmath,amssymb,aps,superscriptaddress]{revtex4-2}
\usepackage{graphicx}
\usepackage{hyperref}
\usepackage{color}
\usepackage{makecell}
\usepackage{listings}
\begin{document}
\title{Inter-Module Surface-Code Communication \\at Full Distance with $\boldsymbol{d}$ Noisy Links and $\boldsymbol{d/2}$ Rounds}

\author{Yuga Hirai}
\email{yuga917@keio.jp}
\affiliation{Department of Applied Physics and Physico-Informatics, Keio University, Kanagawa, Japan}
\affiliation{RIKEN Center for Quantum Computing, Saitama, Japan}

\author{Yasunari Suzuki}
\email{yasunari.suzuki@riken.jp}
\affiliation{RIKEN Center for Quantum Computing, Saitama, Japan}

\date{\today}

\begin{abstract}
Modular architectures are a promising route to large-scale fault-tolerant quantum computers. However, the links between modules are much noisier than the gates within a module, so the number of inter-module links and rounds should be kept small. In the surface code, conventional inter-module lattice surgery requires $2d$ noisy links per round and $d$ rounds of syndrome extraction to preserve the full fault distance $d$. Although extensive efforts have been made to reduce the number of links, they cannot preserve the full fault distance, require more than $d$ links, or require $d$ syndrome-extraction rounds. Moreover, the existing literature mainly focuses on inter-module lattice surgery, and the applicability of these techniques to boundary-connected surface codes has not been well studied.
Here, we propose inter-module surface-code communication protocols that require only $d$ noisy links per round and $d/2$ syndrome-extraction rounds while preserving the full fault distance. To reduce noisy links and syndrome-extraction rounds, we use the hex-grid implementation of the surface code and temporally encoded lattice surgery. This combination also keeps the decoding graphs matchable. We also show that our interfaces can be applied to boundary-connected surface codes to implement hyperbolic surface codes. Although there are weight-six and weight-eight stabilizers that span multiple modules, we provide syndrome-extraction circuits on a hex-grid lattice that preserve the fault distance with only four layers of CNOT gates. We numerically evaluate their logical error rates under circuit-level noise models and explore several physical interfaces, such as long-range couplers with direct CNOT gates and Bell-pair links that support asynchronous Bell-pair generation or Bell measurements.

\end{abstract}

\maketitle

\section{Introduction}
Quantum computers enable us to efficiently solve several problems that classical computers cannot solve efficiently, such as decryption problems \cite{gidney2025factor,khattar2026quantum,gidney2021factor,shor1994algorithms,shor1999polynomial,babbush2026securing} and quantum physics simulations \cite{low2025fast,rubin2023fault,low2026denser}. However, they are highly susceptible to noise and easily lose their information without error correction. Thus, the information must be encoded in a quantum error-correcting code, and the computation must be executed while errors are detected and corrected.

One of the most promising quantum error-correcting codes is the surface code, because it can be implemented with only planar nearest-neighbor connectivity on a square grid, can be decoded by a simple and efficient algorithm called sparse blossom~\cite{higgott2025sparse}, has a high threshold of $p_{\rm th}^{\rm (bulk)} \sim 0.01$, and supports logical operations through lattice surgery~\cite{horsman2012surface}. Owing to this simple structure, it has already been demonstrated on real devices~\cite{krinner2022realizing,zhao2022realization,google2023suppressing,google2025quantum,he2025experimental,vezvaee2026surface,eickbusch2026resolving}. Moreover, the surface code suppresses the logical error rate exponentially even when it contains a noisy seam~\cite{fowler2010surface,ramette2024fault,shalby2025optimized,marton2025lattice}. As the noisy region is two-dimensional in spacetime, its threshold is much higher, $p_{\rm th}^{\rm (seam)}\sim 0.1$~\cite{ramette2024fault}. 
In the conventional approach, $2d$ noisy links per round and $d$ rounds of syndrome extraction are required to preserve the full fault distance. Although extensive efforts have been made to reduce these costs~\cite{shalby2025optimized,jacinto2026network,haug2025lattice,schmidt2026resource}, further reduction remains desirable.

In this work, we reduce the overhead of inter-module communication. First, we propose a new protocol that requires only $d$ noisy links per round while preserving the full fault distance. We use the fact that the hex-grid implementation requires lower connectivity and apply this insight to the seam. Additionally, we have recently found that this hex-grid implementation completely eliminates hook-error effects \cite{hirai2026no}, so the resulting protocol clearly preserves the full distance. We investigate this protocol in circuit-level noise simulations, both with long-range couplers and with protocols that consume Bell pairs, perform Bell measurements, or both. We observe that the proposed method using both Bell pairs and Bell measurements has lower logical error rates than those of the previous work in Ref.~\cite{haug2025lattice}.

Second, using temporally encoded lattice surgery~(TELS)~\cite{chamberland2022universal}, we reduce the average number of rounds per lattice-surgery operation asymptotically to $d/2$ without losing distance. We encode the lattice-surgery operations with a classical iceberg code. In this construction, the whole circuit, including the outer iceberg code, can be decoded all at once by a matching decoder, using the same techniques as in Ref.~\cite{gidney2025yoked}. To preserve matchability, we use the Bell-pair generation circuit for the inter-module communication and believe that this choice entails no loss of generality. We then test the protocol in circuit-level noise simulations and confirm that it has lower logical error rates than those of individual Bell-pair generation that uses only $d/2$ rounds of lattice surgery.

Furthermore, the proposed hex-grid communication can be naturally extended to the modular hyperbolic surface code composed of boundary-connected modules~\cite{higgott2026low}. Although this requires high-weight stabilizers at the corners of modules, we propose circuits that extract weight-six and weight-eight stabilizer syndromes with only four layers of CNOT gates, and we apply them to the \{4,8\} and \{4,6\} surfaces. We observe that all these implementations achieve the full fault distance under the graphlike error search in Stim~\cite{gidney2021stim}. Additionally, we test several CNOT schedules of the hex-grid implementation and find that the walking circuit of Ref.~\cite{low2026denser} has the lowest error rates.

This paper is organized as follows. In Sec.~\ref{sec:preliminaries}, we review surface-code modules, inter-module lattice surgery with noisy links, and TELS. In Sec.~\ref{sec:fewer_links}, we present the hex-grid inter-module interfaces for long-range coupler links and Bell-pair links, and then combine them with TELS. In Sec.~\ref{sec:numerical_simulation}, we evaluate the logical error rates of the proposed protocols under circuit-level noise. In Sec.~\ref{sec:extension}, we extend the interfaces to the modular hyperbolic surface codes. Finally, in Sec.~\ref{sec:discussion}, we summarize our results and discuss future work.

\section{Preliminaries}
\label{sec:preliminaries}

\begin{figure}[t]
  \centering
  \includegraphics[width=0.46\textwidth]{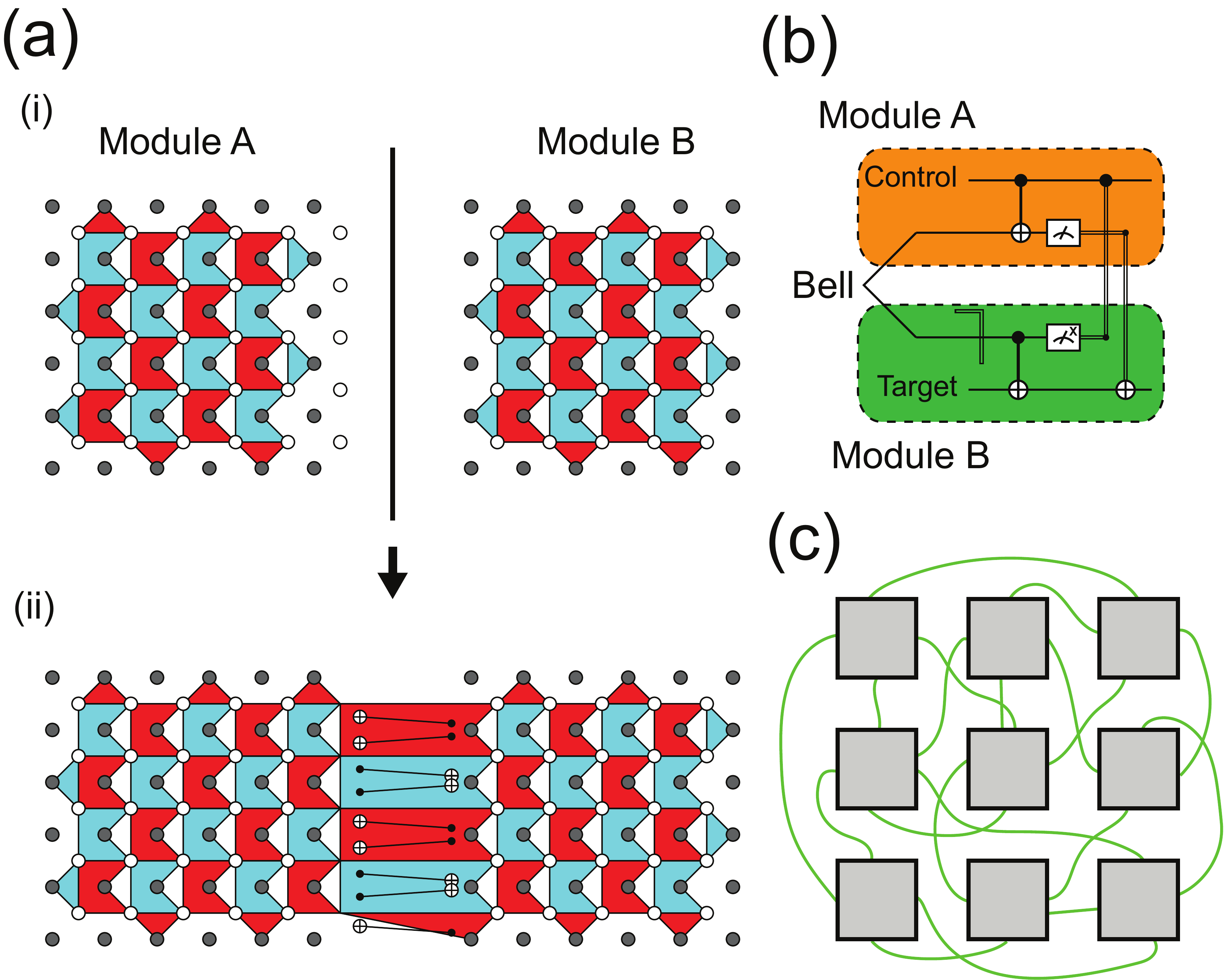}
  \caption{\textbf{(a)} Inter-module lattice surgery with $2d$ noisy links per round. \textbf{(b)} Inter-module CNOT implementation with a Bell pair. \textbf{(c)} Connections between multiple modules.}
  \label{fig:preliminary}
\end{figure}

In this section, we review the fundamental concepts of communication between multiple modules using surface-code lattice surgery, which we call \textit{inter-module lattice surgery}. We then introduce a technique to reduce the average number of syndrome-extraction rounds in lattice surgery across multiple logical operations by temporally encoding the operations into a classical error-correcting code defined in the time direction \cite{chamberland2022universal}.

\subsection{Surface-Code Modules}
The surface code is defined on a square lattice as shown in Fig.~\ref{fig:preliminary}~(a). The white and gray circles represent data and measure qubits, respectively. The Z-type stabilizers are defined by the blue shapes and the X-type stabilizers are defined by the red shapes. The stabilizers are defined on both data and measure qubits. A logical operator is a string of Pauli operators of a single type that connects two distinct boundaries of the same type. In Fig.~\ref{fig:preliminary}(a), the logical Z operator connects the two vertical Z-type boundaries, and the logical X operator connects the two horizontal X-type boundaries. Since the code distance is the minimum weight of a nontrivial logical operator, the distance of the surface code equals the side length of the square.

In the surface code, each stabilizer is measured by using a measure qubit and a sequence of four layers of CNOT gates. There are some degrees of freedom in the schedule of the CNOT gates even in the four layers of CNOTs, and each schedule has different characteristics in terms of error propagation. In some schedules, a single error on a measure qubit can propagate to multiple data qubits and reduce the distance in certain layouts of the surface code; such errors are called \textit{hook errors}. Thus, the schedule of the CNOT gates is carefully chosen so that the hook errors are not aligned with the logical operators. Fortunately, we recently found a schedule in which the hook-error effects are completely eliminated in arbitrary square tiling layouts~\cite{hirai2026no}. Thus, the distance is never reduced by hook errors. This schedule also reduces the degree of connectivity from four to three, and these advantages are key to our efficient inter-module communication protocol.

\subsection{Noisy Links Between Modules}
Establishing high-fidelity two-qubit gates or Bell-pair operations between distant modules is crucial for realizing inter-module lattice surgery on superconducting-qubit modules. Available technologies depend on the scale of communication. In multi-module packages, inter-module CZ gates with fidelities above 99\% have been achieved with tunable and static couplers~\cite{field2024modular,norris2026performance}. A bus resonator yielded an average CZ fidelity of 99\%~\cite{wang2026implementation}. Centimeter-scale experiments demonstrated Bell-pair generation~\cite{burkhart2021error} and CNOT teleportation between cavity-encoded qubits~\cite{chou2018deterministic}.
For long-range connections, Niu et al.~\cite{niu2023low} demonstrated Bell-state generation with a fidelity of approximately 99\% between superconducting-qubit modules connected by a $25~{\rm cm}$ coaxial cable. Song et al.~\cite{song2025realization} demonstrated a direct CNOT gate with a fidelity of approximately 99\% between superconducting-qubit modules separated by $30~{\rm cm}$. Inter-module quantum communication over longer distances has also been investigated~\cite{heya2025randomized,sundaresan2026meter,zhong2021deterministic,magnard2020microwave,storz2023loophole,qiu2025deterministic}.
Motivated by these experimental advances, we consider a representative noise model with intra-module and inter-module error rates of 0.1\% and 1\%, respectively. We also investigate a broader range of inter-module error rates to assess the sensitivity of our protocols to communication noise.

\subsection{Inter-Module Lattice Surgery}
Lattice surgery \cite{horsman2012surface} is an operation that performs a joint Pauli measurement of two surface-code patches. In the operation, new stabilizers are added so that the product of some of them equals the product of the two logical operators of the two patches, as shown in Fig.~\ref{fig:preliminary}~(a) (i) and (ii). In this figure, the product of the new X-type stabilizers is equal to the product of the two logical X operators of the two patches. Therefore, measuring them performs a joint logical XX measurement. However, this XX measurement is sensitive to measurement errors between the patches. Thus, we need to perform $d$ rounds of syndrome extraction so that these errors can be detected while ensuring that the time-like distance is $d$. In this procedure, the two logical Z operators are merged so that they commute with the XX measurement. Additional Z-type stabilizers between the patches are measured to protect the merged logical ZZ operator.

When the two patches are in different modules, as shown in the figure, the surface code can no longer be implemented with only nearest-neighbor connectivity. Thus, it requires inter-module gates realized using either long-range couplers or pre-shared Bell pairs between the modules. In the case of long-range couplers, the physical long-range CNOT gates shown in the figure are implemented directly by the couplers. In the case of pre-shared Bell pairs, the CNOT gates are decomposed into the circuit shown in Fig.~\ref{fig:preliminary}~(b), which performs CNOT gates between each qubit of the Bell pair and the qubit in the same module.

Although the physical error rates for inter-module operations are assumed to be 10 times higher than those for intra-module ones, the surface code can fortunately suppress the logical error rate as the code distance increases~\cite{ramette2024fault}. This is because the seam between the modules is confined to a two-dimensional (1D space + 1D time) region of spacetime, where the surface code has a higher threshold of about 10\% compared with 1\% in the three-dimensional (2D space + 1D time) bulk.

\subsection{Boundary-Connected Surface Codes}
Inter-module connectivity can further enhance the scalability of quantum error-correcting codes by enabling the construction of a single large quantum error-correcting code across multiple modules. Consider a modular architecture in which each module hosts a planar surface-code patch. By connecting these patches along their boundaries with inter-module gates, we can construct a surface code on a surface with a more general topology. 

A regular tiling of a surface is specified by its Schl\"afli symbol $\{p,q\}$, where each face is a regular $p$-gon and $q$ faces meet at every vertex. If we divide a large surface code into a grid of square~(4-gon) patches, this corresponds to the Euclidean tiling $\{4,4\}$. Tilings with $1/p+1/q<1/2$, in contrast, are hyperbolic. If each face of a $\{4,q\}$ tiling with $q>4$ is a square module containing an $L \times L$ array of qubits, the result is a semi-hyperbolic surface code. Figures\,\ref{fig:disc_genus3} and \ref{fig:disc_genus2} show examples of \{4,8\} and \{4,6\} tilings with $L=5$, respectively.

Long-range connections between module boundaries enable the implementation of such hyperbolic tilings using planar modules, as illustrated in Fig.~\ref{fig:preliminary}(c), where the gray squares represent modules and the green lines represent inter-module connections. A key advantage of hyperbolic surface codes is that they can achieve a nonvanishing asymptotic encoding rate, overcoming a fundamental limitation of conventional surface codes. Recently, Ref.~\cite{higgott2026low} demonstrated through circuit-level simulations that modular semi-hyperbolic surface codes can reduce the number of physical qubits per logical qubit by a factor of ten compared with conventional surface codes. These results suggest that boundary-connected modular architectures offer a promising approach to reducing the resource overhead of large-scale fault-tolerant quantum computers. In Sec.~\ref{sec:extension}, we extend our analysis to such boundary-connected architectures. For a more detailed explanation of hyperbolic surface codes, please refer to Ref.\,\cite{higgott2026low}.

\subsection{Temporally Encoded Lattice Surgery}
\label{sec:tels}
Generally, a lattice-surgery operation requires $d$ rounds of syndrome extraction to detect time-like errors at code distance $d$. When multiple mutually commuting lattice-surgery operations are performed, this cost can be reduced to asymptotically $d/2$ rounds per operation on average in the limit of a large number of operations by temporally encoding the operations into a classical code in the time direction. We regard each lattice-surgery operation as a logical Pauli measurement denoted by $S_i$ and denote the set of $k$ operations as $\{S_0, S_1, \ldots, S_{k-1}\} $. The product of all operations $S_\text{all} = \prod_{i=0}^{k-1}S_i$ also commutes with every element of the set. Clearly, if each operation in the set is performed with $d/2$ rounds, its time-like distance is only $d/2$. However, by adding the redundant operation $S_\text{all}$ to the set and performing it with $d/2$ rounds as well, we can detect a logical error among all the operations including $S_\text{all}$ by taking the XOR of all the measurement outcomes, and it does not affect the overall logical operation because $S_\text{all}$ commutes with all the other operations. Thus, overall, the scheme can detect $d-1$ errors on the surface code while keeping the average number of rounds per operation at asymptotically $d/2$, when $k$ is very large. Note that this is a special case of temporally encoded lattice surgery~(TELS) in which a classical iceberg code is used for the encoding. We refer the reader to Ref.~\cite{chamberland2022universal} for the general version.

\begin{figure}[b]
  \centering
  \includegraphics[width=0.45\textwidth]{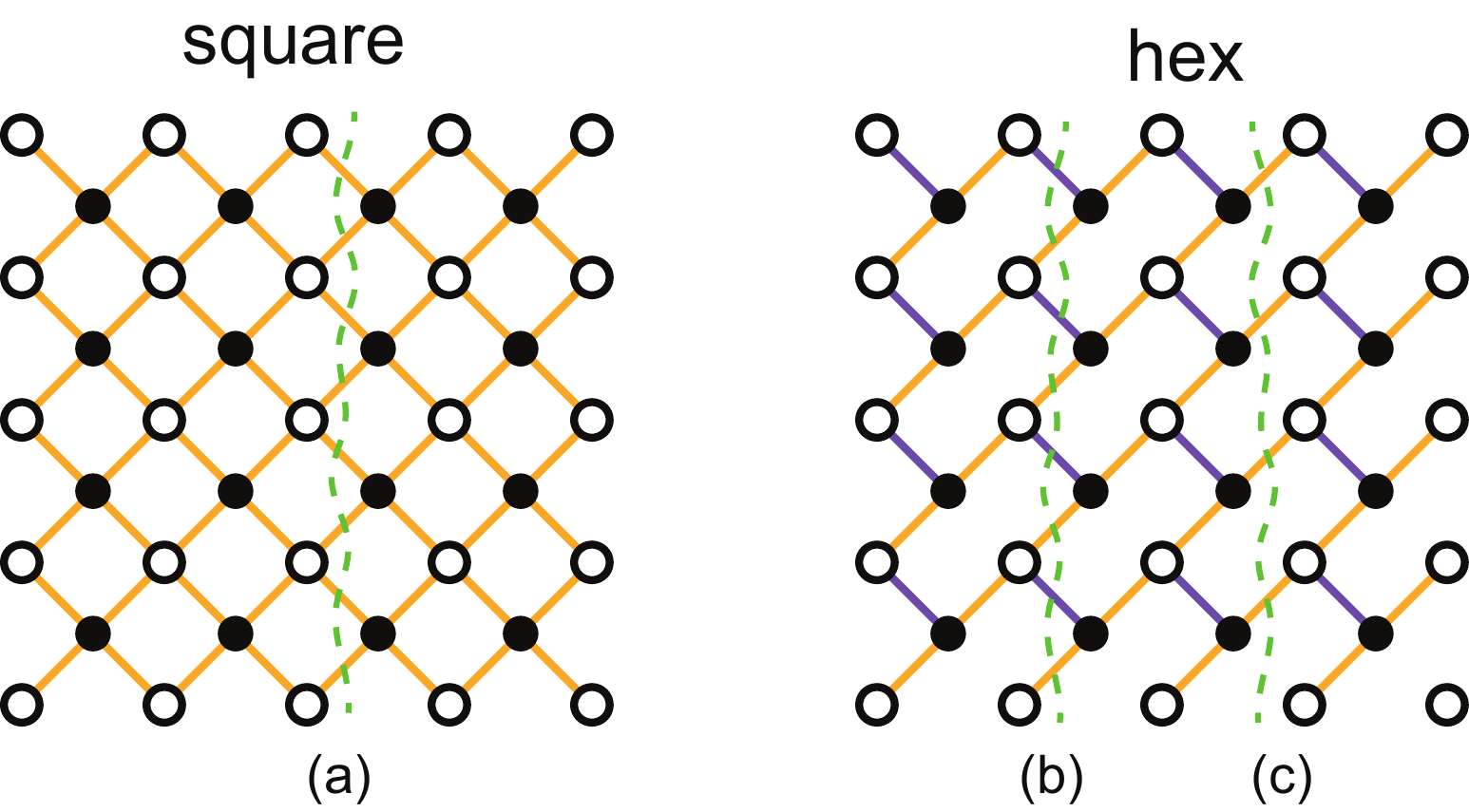}
  \caption{Square- and hex-grid connectivity. The color of each connection represents the number of CNOT gates per round: orange for one, and purple for two. The green dashed lines represent the candidate seams: \textbf{(a)} requires $2d$ links and uses every link once, \textbf{(b)} requires $2d$ links and uses half of the links twice, and \textbf{(c)} requires $d$ links and uses every link once.}
  \label{fig:connectivity}
\end{figure}

\subsection{Related Work}
Inter-module lattice surgery was proposed in Ref.\,\cite{fowler2010surface}, and its seam-error properties were explored in Ref.\,\cite{ramette2024fault}. Its implementation was extended to rotated surface codes in Refs.\,\cite{shalby2025optimized,jacinto2026network}. These works simply split rectangular surface codes into two patches, replacing $2d$ CNOT gates per round with inter-module CNOT gates using $2d$ noisy links. There have been efforts to reduce the hardware requirement on interconnects. Reference\,\cite{haug2025lattice} reduces the number of noisy links from $2d$ to $d$ by measuring weight-four stabilizers with two ancilla qubits connected by one noisy link, at the cost of a reduced fault distance of $\lfloor (3d+2)/4 \rfloor$ due to hook errors. Reference\,\cite{thakur2026syndrome} achieves a better fault distance of $d-1$ using $d$ noisy links, but this method relies on the use of CXX gates to keep the CNOT depth at four. Reference\,\cite{schmidt2026resource} proposes the design of syndrome-extraction circuits for lattice surgery by extending the ZX-calculus.

\section{Inter-Module Lattice Surgery with Fewer Links}
\label{sec:fewer_links}
In this section, we propose a new protocol that implements inter-module lattice surgery at full distance with $d$ noisy links and $d/2$ rounds. It is inspired by two facts: the hex-grid implementation reduces the connectivity from four to three, and TELS can reduce the average number of syndrome-extraction rounds in lattice surgery. First, we show how the hex-grid implementation reduces the number of links from $2d$ to $d$ while preserving the distance. We then apply TELS to such a protocol and obtain a protocol that requires only $d$ noisy links and $d/2$ rounds.

\subsection{Hex-Grid Inter-Module Interface}
\subsubsection{Long-Range Coupler Links}
When the modules are sufficiently close, we can directly implement two-qubit gates between them using long-range couplers. In this case, we choose the position of the seam and replace the couplers crossing it with long-range couplers. Since this replacement leaves the circuit structure unchanged and affects only the error probabilities in our noise model, the fault distance is preserved. Figure~\ref{fig:connectivity} illustrates the connectivity of the square- and hex-grid implementations. Orange and purple edges indicate connections used for one and two CNOT gates per round, respectively. The green dashed lines indicate candidate seams.

In the square-grid implementation, every seam requires $2d$ links as shown in Fig.~\ref{fig:connectivity}~(a). On the other hand, in the hex-grid implementation, there are two kinds of seams, shown in Fig.~\ref{fig:connectivity}~(b)~and~(c). In (b), the seam requires $2d$ links and, even worse, uses half of the links twice. Thus, it may significantly increase the logical error rate. In this work, we adopt the configuration in Fig.~\ref{fig:connectivity}(c), which requires only $d$ links, each used exactly once per round. \href{https://algassert.com/crumble#circuit=Q(0,0)0;Q(0,1)1;Q(0,2)2;Q(0,3)3;Q(0,4)4;Q(0.5,0.5)5;Q(0.5,1.5)6;Q(0.5,2.5)7;Q(0.5,3.5)8;Q(0.5,4.5)9;Q(1,0)10;Q(1,1)11;Q(1,2)12;Q(1,3)13;Q(1,4)14;Q(1.5,0.5)15;Q(1.5,1.5)16;Q(1.5,2.5)17;Q(1.5,3.5)18;Q(1.5,4.5)19;Q(2,0)20;Q(2,1)21;Q(2,2)22;Q(2,3)23;Q(2,4)24;Q(2.5,0.5)25;Q(2.5,1.5)26;Q(2.5,2.5)27;Q(2.5,3.5)28;Q(2.5,4.5)29;Q(5,0)30;Q(5,1)31;Q(5,2)32;Q(5,3)33;Q(5,4)34;Q(5.5,0.5)35;Q(5.5,1.5)36;Q(5.5,2.5)37;Q(5.5,3.5)38;Q(5.5,4.5)39;Q(6,0)40;Q(6,1)41;Q(6,2)42;Q(6,3)43;Q(6,4)44;Q(6.5,0.5)45;Q(6.5,1.5)46;Q(6.5,2.5)47;Q(6.5,3.5)48;POLYGON(0,0,1,0.25)10_20_21_11;POLYGON(0,0,1,0.25)1_11_12_2;POLYGON(0,0,1,0.25)21_31_32_22;POLYGON(0,0,1,0.25)23_33_34_24;POLYGON(0,0,1,0.25)12_22_23_13;POLYGON(0,0,1,0.25)3_13_14_4;POLYGON(0,0,1,0.25)30_40_41_31;POLYGON(0,0,1,0.25)32_42_43_33;POLYGON(0,0,1,0.25)0_1;POLYGON(0,0,1,0.25)2_3;POLYGON(0,0,1,0.25)41_42;POLYGON(0,0,1,0.25)43_44;POLYGON(1,0,0,0.25)0_10_11_1;POLYGON(1,0,0,0.25)11_21_22_12;POLYGON(1,0,0,0.25)20_30_31_21;POLYGON(1,0,0,0.25)22_32_33_23;POLYGON(1,0,0,0.25)2_12_13_3;POLYGON(1,0,0,0.25)13_23_24_14;POLYGON(1,0,0,0.25)31_41_42_32;POLYGON(1,0,0,0.25)33_43_44_34;POLYGON(1,0,0,0.25)20_10;POLYGON(1,0,0,0.25)40_30;POLYGON(1,0,0,0.25)14_4;POLYGON(1,0,0,0.25)34_24;TICK;R_5_15_25_35_6_16_26_36_7_17_27_37_8_18_28_38_29_19_9_39_48_45_46_47;MARKZ(0)29;MARKZ(1)28;MARKZ(2)38;MARKZ(3)26;MARKZ(4)36;TICK;H_15_6_17_8_28_26_35_37_39_29_19_9;TICK;CX_28_23_13_18_22_27_26_21_20_25_15_10_0_5_11_16_17_12_6_1_2_7_8_3_33_38_37_32_31_36_35_30_42_47_39_34_19_14_40_45;TICK;CX_28_33_23_27_17_22_12_16_6_11_1_5_15_20_21_25_26_31_35_40_41_45_32_36_37_42_43_47_34_38_39_44_19_24_14_18_8_13_3_7;TICK;CX_27_32_22_26_13_17_18_23_24_28_9_14_4_8_29_34_25_30_16_21_11_15_5_10_2_6_7_12_38_43_33_37_42_46_36_41_31_35_44_48;TICK;CX_27_22_23_28_29_24_21_26_25_20_10_15_16_11_5_0_1_6_12_17_18_13_7_2_3_8_9_4_38_33_32_37_36_31_30_35_41_46_43_48;TICK;H_27_18_7_16_5_25_9_19_29_39_38_36;TICK;M_5_15_25_35_6_16_26_36_7_17_27_37_8_18_28_38_29_19_9_39_48_45_46_47;MARKZ(0)29;MARKZ(1)27;MARKZ(2)28;MARKZ(3)25;MARKZ(4)26;TICK;R_5_15_25_35_6_16_26_36_7_17_27_37_8_18_28_38_29_19_9_39_48_45_46_47;MARKZ(0)29;MARKZ(1)27;MARKZ(2)28;MARKZ(3)25;MARKZ(4)26;TICK;H_27_18_7_16_5_25_9_19_29_39_38_36;TICK;CX_27_22_23_28_29_24_21_26_25_20_10_15_16_11_5_0_1_6_12_17_18_13_7_2_3_8_9_4_38_33_32_37_36_31_30_35_41_46_43_48;TICK;CX_27_32_25_30_16_21_22_26_13_17_18_23_24_28_9_14_4_8_7_12_2_6_11_15_5_10_36_41_31_35_42_46_33_37_38_43_44_48_29_34;TICK;CX_28_33_23_27_17_22_12_16_6_11_15_20_1_5_21_25_26_31_35_40_41_45_32_36_37_42_43_47_34_38_39_44_19_24_14_18_8_13_3_7;TICK;CX_28_23_22_27_26_21_20_25_15_10_0_5_11_16_17_12_6_1_2_7_13_18_8_3_19_14_39_34_33_38_37_32_31_36_35_30_46_41_48_43;TICK;H_15_6_17_8_28_26_35_37_39_29_19_9;TICK;M_5_15_25_35_6_16_26_36_7_17_27_37_8_18_28_38_29_19_9_39_48_45_46_47;MARKZ(0)29;MARKZ(1)28;MARKZ(2)38;MARKZ(3)26;MARKZ(4)36}{The Crumble circuit is available here.}

\begin{figure}[b]
  \centering
  \includegraphics[width=0.48\textwidth]{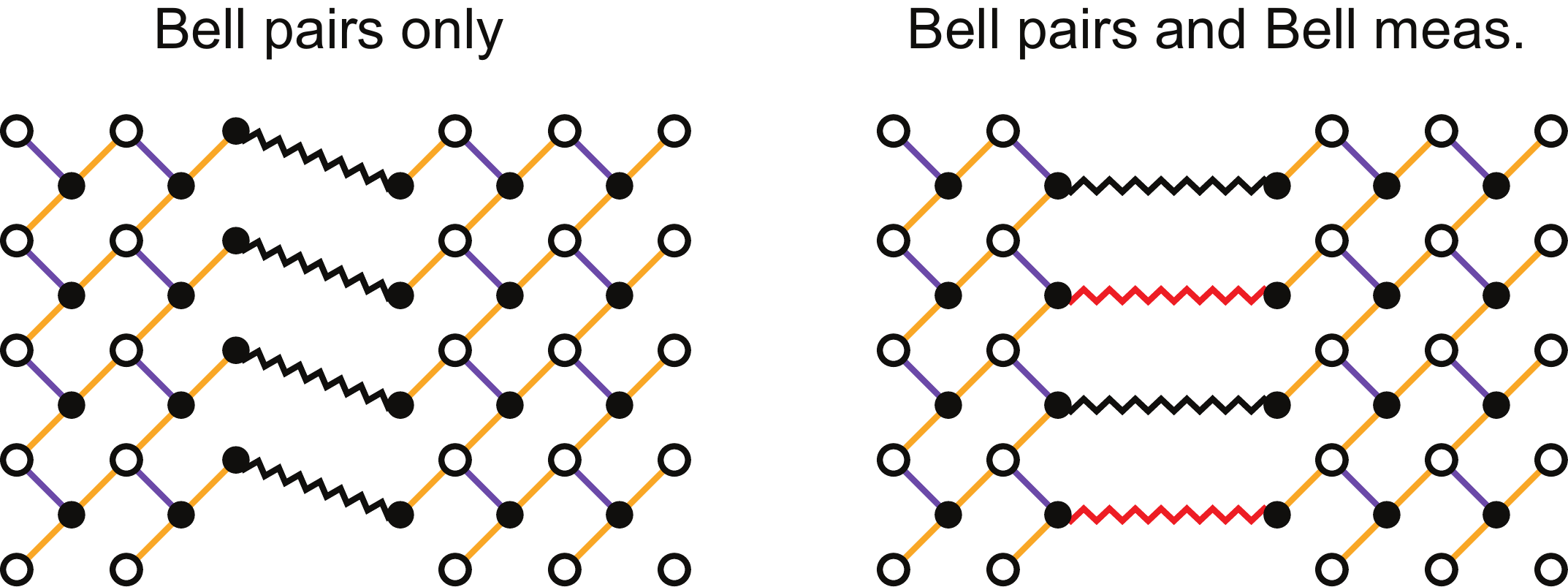}
  \caption{\textbf{(Left)} Interface consuming $d$ Bell pairs per round. \textbf{(Right)} Interface consuming $d/2$ Bell pairs and performing $d/2$ Bell measurements per round. The black zigzag lines represent pre-shared Bell pairs, and the red zigzag lines represent the qubit pairs on which Bell measurements are performed.}
  \label{fig:interface}
\end{figure}

\subsubsection{Bell-Pair Links}
Although long-range couplers provide a straightforward implementation of inter-module gates, achieving high-fidelity gates becomes increasingly challenging as the distance between modules increases. Moreover, if inter-module CNOT gates take longer than intra-module CNOT gates, the resulting delays may introduce additional idle errors. Bell-pair-based operations can alleviate these limitations by allowing Bell pairs to be prepared in advance and Bell measurements to be performed after the local gate sequence. This flexibility comes at the cost of additional ancilla qubits for inter-module communication.

Replacing each inter-module CNOT gate in the preceding construction with the circuit shown in Fig.~\ref{fig:preliminary}(b) yields the Bell-pair interface shown in the left panel of Fig.~\ref{fig:interface}. The black zigzag lines represent pre-shared Bell pairs. \href{https://algassert.com/crumble#circuit=Q(0,0)0;Q(0,1)1;Q(0,2)2;Q(0,3)3;Q(0,4)4;Q(0.5,0.5)5;Q(0.5,1.5)6;Q(0.5,2.5)7;Q(0.5,3.5)8;Q(0.5,4.5)9;Q(1,0)10;Q(1,1)11;Q(1,2)12;Q(1,3)13;Q(1,4)14;Q(1.5,0.5)15;Q(1.5,1.5)16;Q(1.5,2.5)17;Q(1.5,3.5)18;Q(1.5,4.5)19;Q(2,0)20;Q(2,1)21;Q(2,2)22;Q(2,3)23;Q(2,4)24;Q(2.5,0.5)25;Q(2.5,1.5)26;Q(2.5,2.5)27;Q(2.5,3.5)28;Q(2.5,4.5)29;Q(3,0)30;Q(3,1)31;Q(3,2)32;Q(3,3)33;Q(3,4)34;Q(4.5,0.5)35;Q(4.5,1.5)36;Q(4.5,2.5)37;Q(4.5,3.5)38;Q(4.5,4.5)39;Q(5,0)40;Q(5,1)41;Q(5,2)42;Q(5,3)43;Q(5,4)44;Q(5.5,0.5)45;Q(5.5,1.5)46;Q(5.5,2.5)47;Q(5.5,3.5)48;Q(5.5,4.5)49;Q(6,0)50;Q(6,1)51;Q(6,2)52;Q(6,3)53;Q(6,4)54;Q(6.5,0.5)55;Q(6.5,1.5)56;Q(6.5,2.5)57;Q(6.5,3.5)58;POLYGON(0,0,1,0.25)10_20_21_11;POLYGON(0,0,1,0.25)1_11_12_2;POLYGON(0,0,1,0.25)21_41_42_22;POLYGON(0,0,1,0.25)23_43_44_24;POLYGON(0,0,1,0.25)12_22_23_13;POLYGON(0,0,1,0.25)3_13_14_4;POLYGON(0,0,1,0.25)40_50_51_41;POLYGON(0,0,1,0.25)42_52_53_43;POLYGON(0,0,1,0.25)0_1;POLYGON(0,0,1,0.25)2_3;POLYGON(0,0,1,0.25)51_52;POLYGON(0,0,1,0.25)53_54;POLYGON(1,0,0,0.25)0_10_11_1;POLYGON(1,0,0,0.25)11_21_22_12;POLYGON(1,0,0,0.25)20_40_41_21;POLYGON(1,0,0,0.25)22_42_43_23;POLYGON(1,0,0,0.25)2_12_13_3;POLYGON(1,0,0,0.25)13_23_24_14;POLYGON(1,0,0,0.25)41_51_52_42;POLYGON(1,0,0,0.25)43_53_54_44;POLYGON(1,0,0,0.25)20_10;POLYGON(1,0,0,0.25)50_40;POLYGON(1,0,0,0.25)14_4;POLYGON(1,0,0,0.25)44_24;TICK;R_5_15_25_45_6_16_26_46_7_17_27_47_8_18_28_48_29_19_9_49_58_55_56_57_30_31_32_33_34_35_36_37_38_39;MARKZ(0)29_34;MARKZ(1)38_48_39;MARKZ(2)28_33_32;MARKZ(3)36_46_37;MARKZ(4)26_31_30;TICK;H_15_6_17_8_28_26_45_47_49_29_19_9_31_30_32_33_34;TICK;CX_28_23_13_18_22_27_26_21_20_25_15_10_0_5_11_16_17_12_6_1_2_7_8_3_43_48_47_42_41_46_45_40_52_57_49_44_19_14_50_55_34_39_33_38_32_37_31_36_30_35;TICK;CX_23_27_17_22_12_16_6_11_1_5_15_20_21_25_45_50_51_55_42_46_47_52_53_57_44_48_49_54_19_24_14_18_8_13_3_7_28_33_26_31_38_43_36_41;TICK;CX_22_26_13_17_18_23_24_28_9_14_4_8_16_21_11_15_5_10_2_6_7_12_48_53_43_47_52_56_46_51_41_45_54_58_27_32_25_30_37_42_29_34_39_44_35_40;TICK;CX_27_22_23_28_29_24_21_26_25_20_10_15_16_11_5_0_1_6_12_17_18_13_7_2_3_8_9_4_48_43_42_47_46_41_40_45_51_56_53_58;TICK;H_27_18_7_16_5_25_9_19_29_49_48_46_38_37_35_36_39;TICK;M_5_15_25_45_6_16_26_46_7_17_27_47_8_18_28_48_29_19_9_49_58_55_56_57_35_36_37_38_39_30_31_32_33_34;MARKZ(0)29_39;MARKZ(1)28_33_34;MARKZ(2)37_27_38;MARKZ(3)26_31_32;MARKZ(4)25_36_35;TICK;R_5_15_25_45_6_16_26_46_7_17_27_47_8_18_28_48_29_19_9_49_58_55_56_57_30_31_32_33_34_35_36_37_38_39;MARKZ(0)29_34;MARKZ(1)28_38_39;MARKZ(2)27_33_32;MARKZ(3)26_36_37;MARKZ(4)25_30_31;TICK;H_27_18_7_16_5_25_9_19_29_49_48_46_30_31_32_33_34;TICK;CX_27_22_23_28_29_24_21_26_25_20_10_15_16_11_5_0_1_6_12_17_18_13_7_2_3_8_9_4_48_43_42_47_46_41_40_45_51_56_53_58_33_38_32_37_31_36_30_35_34_39;TICK;CX_16_21_22_26_13_17_18_23_24_28_9_14_4_8_7_12_2_6_11_15_5_10_46_51_41_45_52_56_43_47_48_53_54_58_27_32_25_30_29_34_39_44_37_42_35_40;TICK;CX_23_27_17_22_12_16_6_11_15_20_1_5_21_25_45_50_51_55_42_46_47_52_53_57_44_48_49_54_19_24_14_18_8_13_3_7_26_31_28_33_38_43_36_41;TICK;CX_28_23_22_27_26_21_20_25_15_10_0_5_11_16_17_12_6_1_2_7_13_18_8_3_19_14_49_44_43_48_47_42_41_46_45_40_56_51_58_53_24_29;TICK;H_15_6_17_8_28_26_45_47_49_29_19_9_35_36_37_38_39;TICK;M_5_15_25_45_6_16_26_46_7_17_27_47_8_18_28_48_29_19_9_49_58_55_56_57_35_36_37_38_39_30_31_32_33_34;MARKZ(0)39_29;MARKZ(1)48_33_34;MARKZ(2)37_38_28;MARKZ(3)31_32_46;MARKZ(4)36_35_26}{The circuit is available in Crumble.} This implementation requires $2d$ additional ancilla qubits in each module to store the pre-shared Bell pairs.

To reduce this overhead, we also propose an interface that combines Bell-pair preparation with Bell measurements, as shown in the right panel of Fig.~\ref{fig:interface}. This interface consumes $d/2$ Bell pairs and performs $d/2$ Bell measurements per round on average, while eliminating one column of ancilla qubits compared with the preceding implementation. The red zigzag lines indicate pairs of qubits on which Bell measurements are performed. \href{https://algassert.com/crumble#circuit=Q(0,0)0;Q(0,1)1;Q(0,2)2;Q(0,3)3;Q(0,4)4;Q(0.5,0.5)5;Q(0.5,1.5)6;Q(0.5,2.5)7;Q(0.5,3.5)8;Q(0.5,4.5)9;Q(1,0)10;Q(1,1)11;Q(1,2)12;Q(1,3)13;Q(1,4)14;Q(1.5,0.5)15;Q(1.5,1.5)16;Q(1.5,2.5)17;Q(1.5,3.5)18;Q(1.5,4.5)19;Q(2,0)20;Q(2,1)21;Q(2,2)22;Q(2,3)23;Q(2,4)24;Q(2.5,0.5)25;Q(2.5,1.5)26;Q(2.5,2.5)27;Q(2.5,3.5)28;Q(2.5,4.5)29;Q(4.5,0.5)30;Q(4.5,1.5)31;Q(4.5,2.5)32;Q(4.5,3.5)33;Q(4.5,4.5)34;Q(5,0)35;Q(5,1)36;Q(5,2)37;Q(5,3)38;Q(5,4)39;Q(5.5,0.5)40;Q(5.5,1.5)41;Q(5.5,2.5)42;Q(5.5,3.5)43;Q(5.5,4.5)44;Q(6,0)45;Q(6,1)46;Q(6,2)47;Q(6,3)48;Q(6,4)49;Q(6.5,0.5)50;Q(6.5,1.5)51;Q(6.5,2.5)52;Q(6.5,3.5)53;POLYGON(0,0,1,0.25)10_20_21_11;POLYGON(0,0,1,0.25)1_11_12_2;POLYGON(0,0,1,0.25)21_36_37_22;POLYGON(0,0,1,0.25)23_38_39_24;POLYGON(0,0,1,0.25)12_22_23_13;POLYGON(0,0,1,0.25)3_13_14_4;POLYGON(0,0,1,0.25)35_45_46_36;POLYGON(0,0,1,0.25)37_47_48_38;POLYGON(0,0,1,0.25)0_1;POLYGON(0,0,1,0.25)2_3;POLYGON(0,0,1,0.25)46_47;POLYGON(0,0,1,0.25)48_49;POLYGON(1,0,0,0.25)0_10_11_1;POLYGON(1,0,0,0.25)11_21_22_12;POLYGON(1,0,0,0.25)20_35_36_21;POLYGON(1,0,0,0.25)22_37_38_23;POLYGON(1,0,0,0.25)2_12_13_3;POLYGON(1,0,0,0.25)13_23_24_14;POLYGON(1,0,0,0.25)36_46_47_37;POLYGON(1,0,0,0.25)38_48_49_39;POLYGON(1,0,0,0.25)20_10;POLYGON(1,0,0,0.25)45_35;POLYGON(1,0,0,0.25)14_4;POLYGON(1,0,0,0.25)39_24;TICK;R_5_15_25_40_6_16_26_41_7_17_27_42_8_18_28_43_29_19_9_44_53_50_51_52_30_31_32_33_34;TICK;MARKZ(0)29_34;MARKZ(1)28_32;MARKZ(2)33_43;MARKZ(3)26_30;MARKZ(4)31_41;TICK;H_15_6_17_8_28_26_40_42_44_29_19_9_30_32_34;TICK;CX_28_33_26_31;TICK;CX_28_23_13_18_22_27_26_21_20_25_15_10_0_5_11_16_17_12_6_1_2_7_8_3_38_43_42_37_36_41_40_35_47_52_44_39_19_14_45_50;TICK;CX_23_27_17_22_12_16_6_11_1_5_15_20_21_25_40_45_46_50_37_41_42_47_48_52_39_43_44_49_19_24_14_18_8_13_3_7_31_36_33_38;TICK;CX_22_26_13_17_18_23_24_28_9_14_4_8_16_21_11_15_5_10_2_6_7_12_43_48_38_42_47_51_41_46_36_40_49_53_32_37_30_35_34_39;TICK;CX_27_22_23_28_29_24_21_26_25_20_10_15_16_11_5_0_1_6_12_17_18_13_7_2_3_8_9_4_43_38_37_42_41_36_35_40_46_51_48_53;TICK;CX_27_32_25_30_29_34;TICK;H_27_18_7_16_5_25_9_19_29_44_43_41_33_31;TICK;M_5_15_25_40_6_16_26_41_7_17_27_42_8_18_28_43_29_19_9_44_53_50_51_52_30_31_32_33_34;MARKZ(0)29;MARKZ(1)33_27;MARKZ(2)34_28;MARKZ(3)31_25;MARKZ(4)32_26;TICK;R_5_15_25_40_6_16_26_41_7_17_27_42_8_18_28_43_29_19_9_44_53_50_51_52_30_31_32_33_34;MARKZ(0)29;MARKZ(1)27_33;MARKZ(2)28_34;MARKZ(3)25_31;MARKZ(4)26_32;TICK;H_27_18_7_16_5_25_9_19_29_44_43_41_31_33;TICK;CX_25_30_27_32_29_34;TICK;CX_27_22_23_28_29_24_21_26_25_20_10_15_16_11_5_0_1_6_12_17_18_13_7_2_3_8_9_4_43_38_37_42_41_36_35_40_46_51_48_53;TICK;CX_16_21_22_26_13_17_18_23_24_28_9_14_4_8_7_12_2_6_11_15_5_10_41_46_36_40_47_51_38_42_43_48_49_53_32_37_34_39_30_35;TICK;CX_23_27_17_22_12_16_6_11_15_20_1_5_21_25_40_45_46_50_37_41_42_47_48_52_39_43_44_49_19_24_14_18_8_13_3_7_33_38_31_36;TICK;CX_28_23_22_27_26_21_20_25_15_10_0_5_11_16_17_12_6_1_2_7_13_18_8_3_19_14_44_39_38_43_42_37_36_41_40_35_51_46_53_48;TICK;CX_28_33_26_31;TICK;H_15_6_17_8_28_26_40_42_44_29_19_9_32_30_34;TICK;M_5_15_25_40_6_16_26_41_7_17_27_42_8_18_28_43_29_19_9_44_53_50_51_52_30_31_32_33_34;MARKZ(0)29_34;MARKZ(1)32_28;MARKZ(2)33_43;MARKZ(3)30_26;MARKZ(4)31_41}{The circuit is available in Crumble.} As shown in Sec.~\ref{sec:numerical_simulation}, under the SI1000 noise model, the interface combining Bell pairs and Bell measurements achieves lower logical error rates than the interface using only Bell pairs. We attribute this improvement, at least in part, to the reduced number of ancilla qubits at the interface.

\begin{figure}[t]
  \centering
  \includegraphics[width=0.25\textwidth]{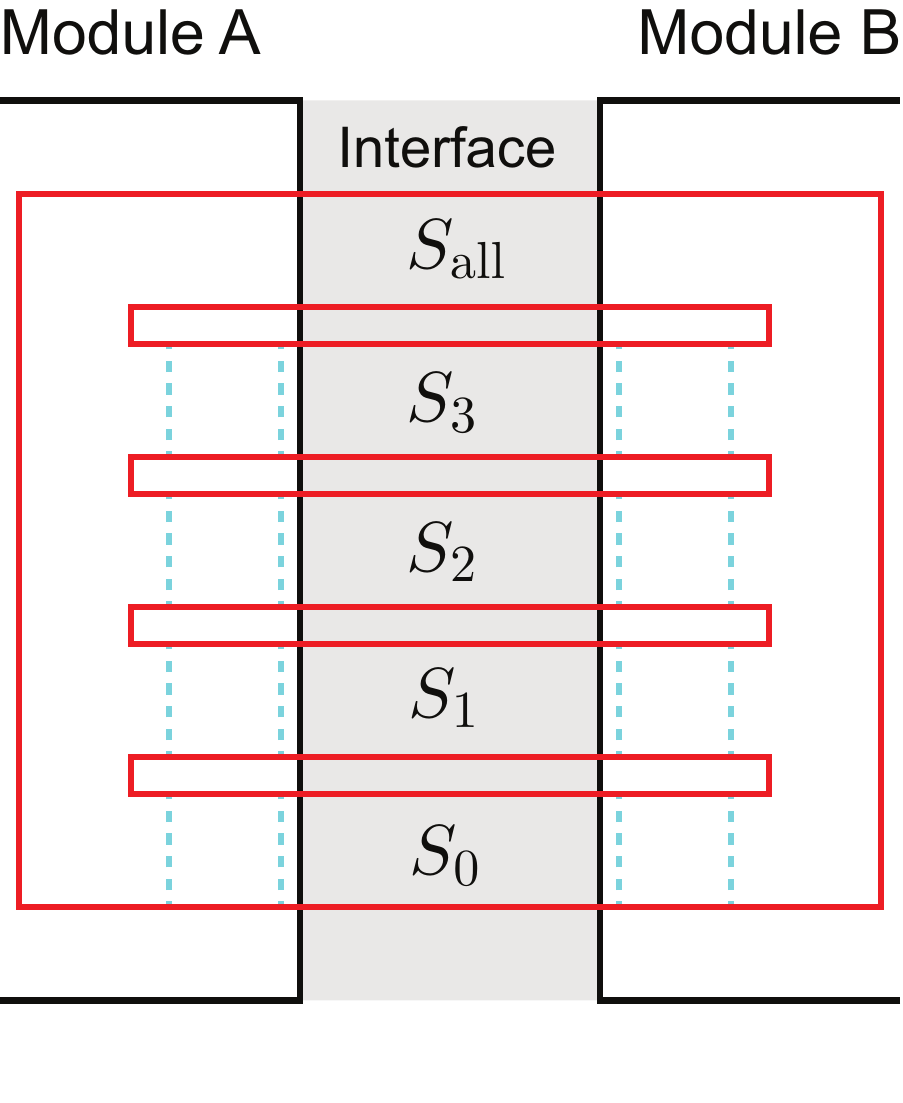}
  \vspace{-15pt}
  \caption{Schematic diagram of inter-module TELS. The dashed blue lines represent the Z-boundary positions of the patches being jointly measured by lattice surgery. The red lines represent X boundaries. Every joint Pauli measurement $S_i$ is in the X basis and straddles the interface.}
  \label{fig:inter_module_tels}
\end{figure}

\begin{figure}[t]
  \centering
  \includegraphics[width=0.40\textwidth]{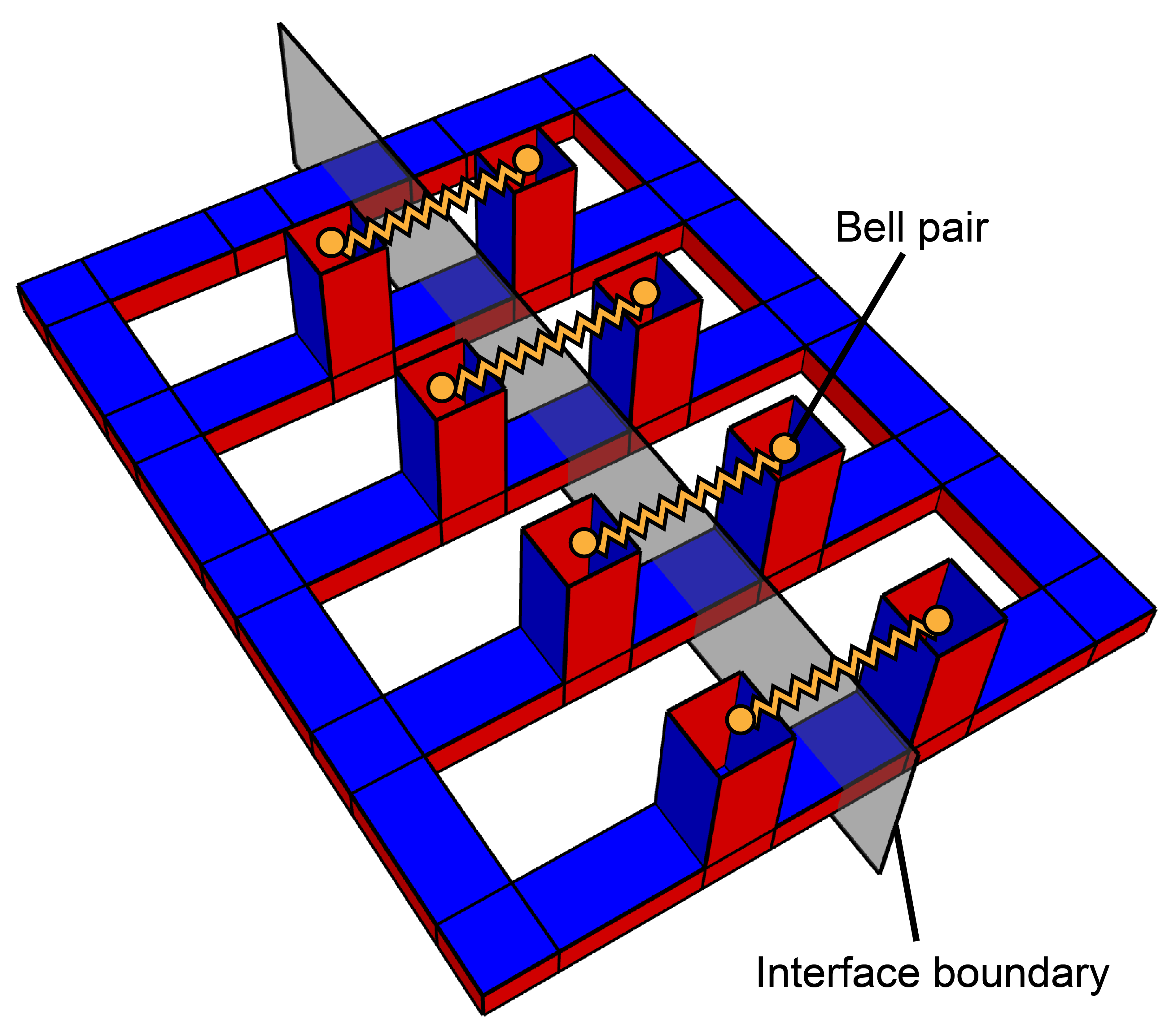}
  \caption{Defect diagram of the logical Bell-pair generation circuit using inter-module TELS. The zigzag lines represent the generated logical Bell pairs. The transparent black wall represents the interface boundary between the modules.}
  \label{fig:defect_diagram}
\end{figure}

\subsection{Inter-Module Temporally Encoded Lattice Surgery}
By applying TELS to our hex-grid approach, we can further reduce the number of noisy inter-module interactions. A schematic diagram and a defect diagram are shown in Figs.~\ref{fig:inter_module_tels} and \ref{fig:defect_diagram}, respectively. The dashed blue lines represent the Z-boundary positions of the patches being jointly measured by lattice surgery. The red lines represent X boundaries. Every joint Pauli measurement $S_i$ is in the X basis and straddles the interface. Because every surface code has two Z boundaries, we can execute all the lattice-surgery operations shown in the figure simultaneously. Then, by the same argument as in Sec.~\ref{sec:tels}, the average number of rounds per operation is $d/2$, so the number of noisy inter-module interactions is also halved on average.

One may wonder how TELS is decoded. In TELS, the measurement outcomes of all the lattice-surgery operations are XORed, which corresponds to taking the XOR of all the X stabilizer-measurement outcomes in Fig.~\ref{fig:inter_module_tels}; the result must be zero if no error occurs. This constraint acts as a metacheck. Thus, by adding this metacheck as a detector, we can naturally decode the code at distance $d$. Note that this additional detector does not break the matchability condition (i.e., every error mechanism flips at most two detectors or can be decomposed into such mechanisms), so that a matching decoder can still be used. Note that Fig.\,\ref{fig:inter_module_tels} shows $k+1$ parallel executions of inter-module lattice surgery; we can make them sequential without changing the number of noisy inter-module gates via a topologically equivalent transformation.

Asymptotic realization of $d/2$ rounds requires several mutually commuting Pauli measurements to be performed in sequence. We can always create such a situation by transforming logical inter-module operations into logical Bell-pair generation and local operations, and then bundling the logical Bell-pair generations for TELS. Therefore, we choose the Bell-pair generation circuit as a benchmark because the metacheck detector can be added without breaking the matchability constraint. 
Because the above transformation incurs additional overhead in execution, one may instead bundle other operations such as logical-qubit teleportation. In such a case, however, the metacheck detector cannot necessarily be added without introducing hyperedges that cannot be decomposed into edges in the decoding graph. How to compile high-level programs into a matchable form is left for future work.

This construction clearly worsens the logical error rate per generated logical Bell pair compared with that of a pair generated by a single $d$-round lattice-surgery operation. This is because the firing rate of the metacheck detector is high, and many logical X errors can occur in the outer path surrounding it. These effects, however, can be suppressed by adding a constant number of rounds and widening the outer path.

\section{Numerical Evaluation}
\label{sec:numerical_simulation}
\subsection{Simulation Setting}
We tested the proposed circuit under the SI1000 circuit-level noise model~\cite{gidney2025yoked}. The bulk has an error rate of $p_\text{bulk}$, and the seam has an error rate of $p_\text{seam}=Np_\text{bulk}$, where $N$ is a multiplier expected to be no less than one. We decoded all the circuits with the two-pass decoder in PyMatching~\cite{fowler2013optimal,higgott2022pymatching}. Here, we show all the results for the SI1000 noise model, and all simulations were executed in Stim~\cite{gidney2021stim}.

\begin{figure}[t]
  \centering
  \includegraphics[width=0.25\textwidth]{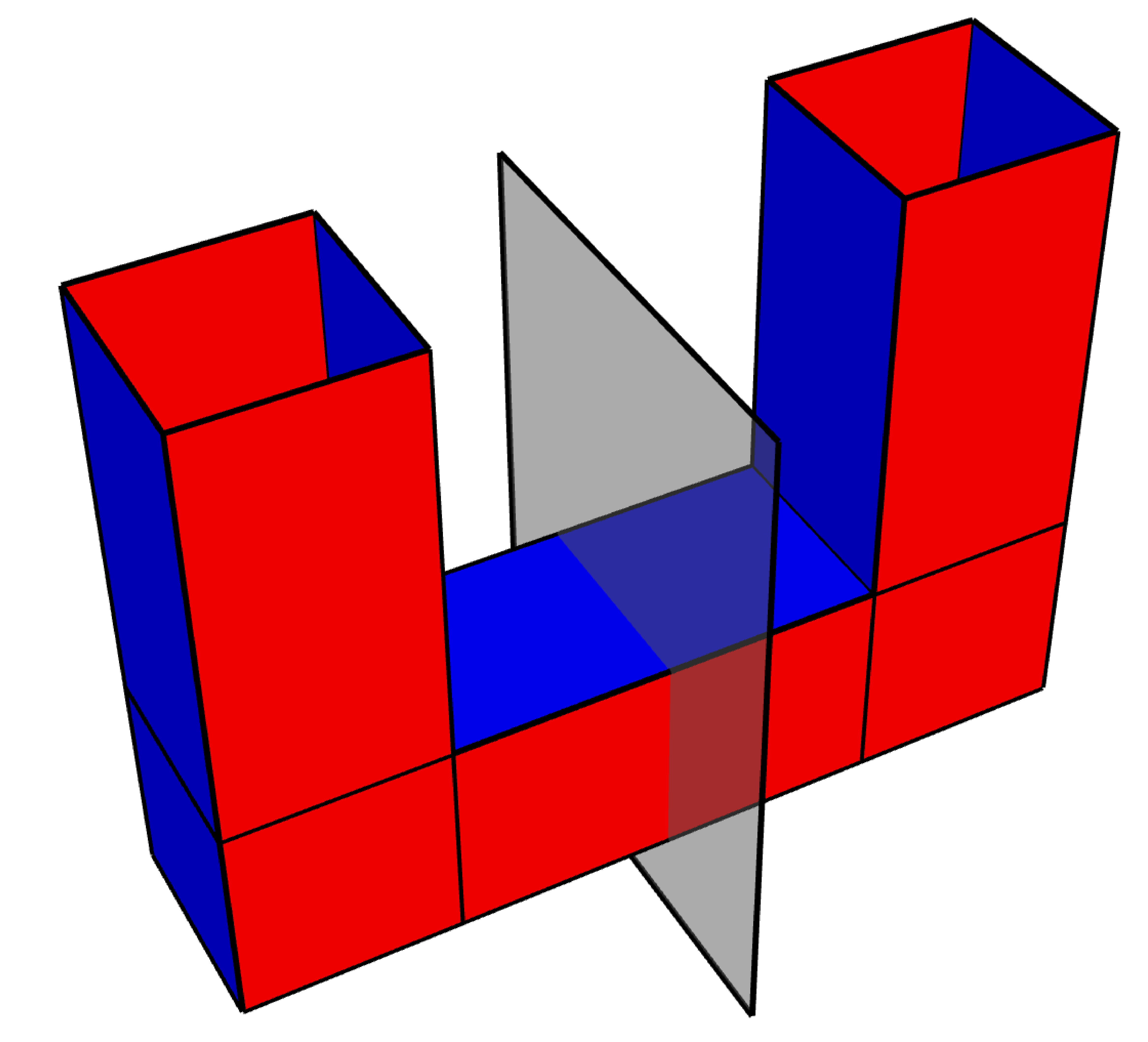}
  \caption{Logical Bell-pair generation circuit. The transparent black wall represents the interface boundary between the modules.}
  \label{fig:benchmark}
\end{figure}

We used the logical Bell-pair generation circuit shown in Fig.\,\ref{fig:benchmark} as a benchmark and tested both the proposed interfaces and previous ones. In the following analysis, we verified that our methods achieve the full fault distance up to $d=11$ under the graphlike error search and up to $d=5$ under the search including hyperedges. To this end, we used the \texttt{shortest\_graphlike\_error} and \texttt{search\_for\_undetectable\_logical\_errors} functions of Stim~\cite{gidney2021stim}.

\subsection{Interface with Long-Range Coupler Links}
\begin{figure}[t]
  \centering
  \includegraphics[width=0.48\textwidth]{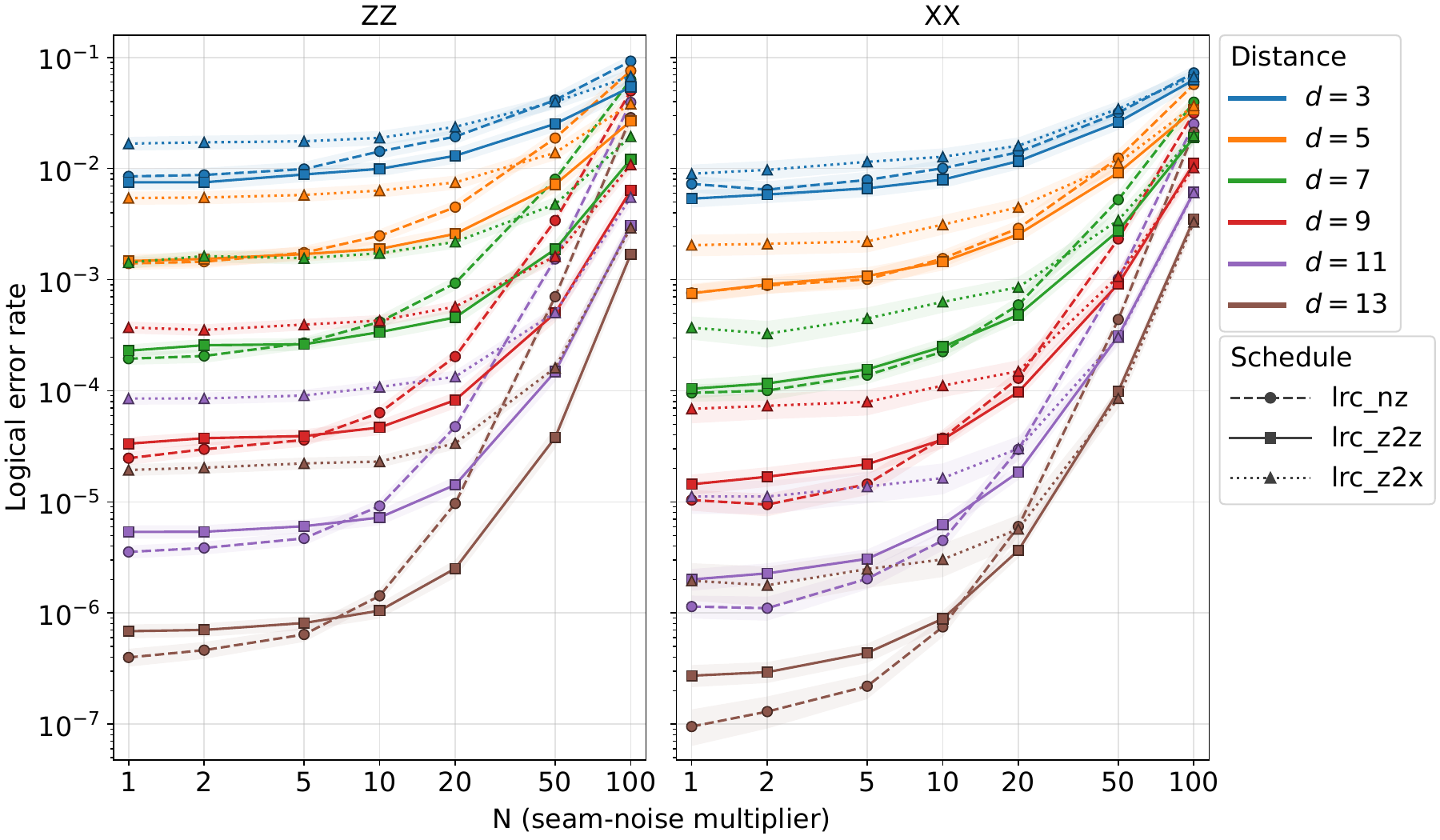}
  \caption{Comparison of logical error rates for CNOT schedule methods. \texttt{nz} denotes the NZ schedule of CNOTs, \texttt{z2z} denotes the hex-grid implementation in which the tiles drift toward the boundaries of the same Pauli type, and \texttt{z2x} denotes the one in which they drift toward the boundaries of the opposite Pauli type.}
  \label{fig:lers_lrc}
\end{figure}

First, we tested inter-module lattice surgery with long-range couplers (\texttt{lrc}). We calculated the logical error rates while varying the multiplier $N$ under three CNOT schedules. We plot the results for ZZ and XX observables in Fig.~\ref{fig:lers_lrc}. In the figure, \texttt{nz} denotes the normal NZ schedule of CNOTs, \texttt{z2z} denotes the hex-grid implementation in which the tiles drift toward the boundaries of the same Pauli type~\cite{mcewen2023relaxing}, and \texttt{z2x} denotes the one in which they drift toward the boundaries of the opposite Pauli type~\cite{hirai2026no}. 

The logical error rates for the ZZ observable are higher than those for the XX observable because its correlation surface is larger than that of the XX observable in the Bell-pair generation circuit. For the ZZ observable, \texttt{z2z} significantly improves the logical error rates compared with those of \texttt{nz} in the large-${N}$ regime. For the XX observable, both have similar logical error rates. Note that \texttt{z2x} has higher logical error rates than the others. This is probably because the hex-grid implementation increases the number of time-like edges in the decoding graph \cite{hirai2026no}. For this reason, we do not test the \texttt{z2x} circuit in the following benchmarks.

\subsection{Interface with Bell-Pair Links}
\begin{figure}[t]
  \centering
  \includegraphics[width=0.48\textwidth]{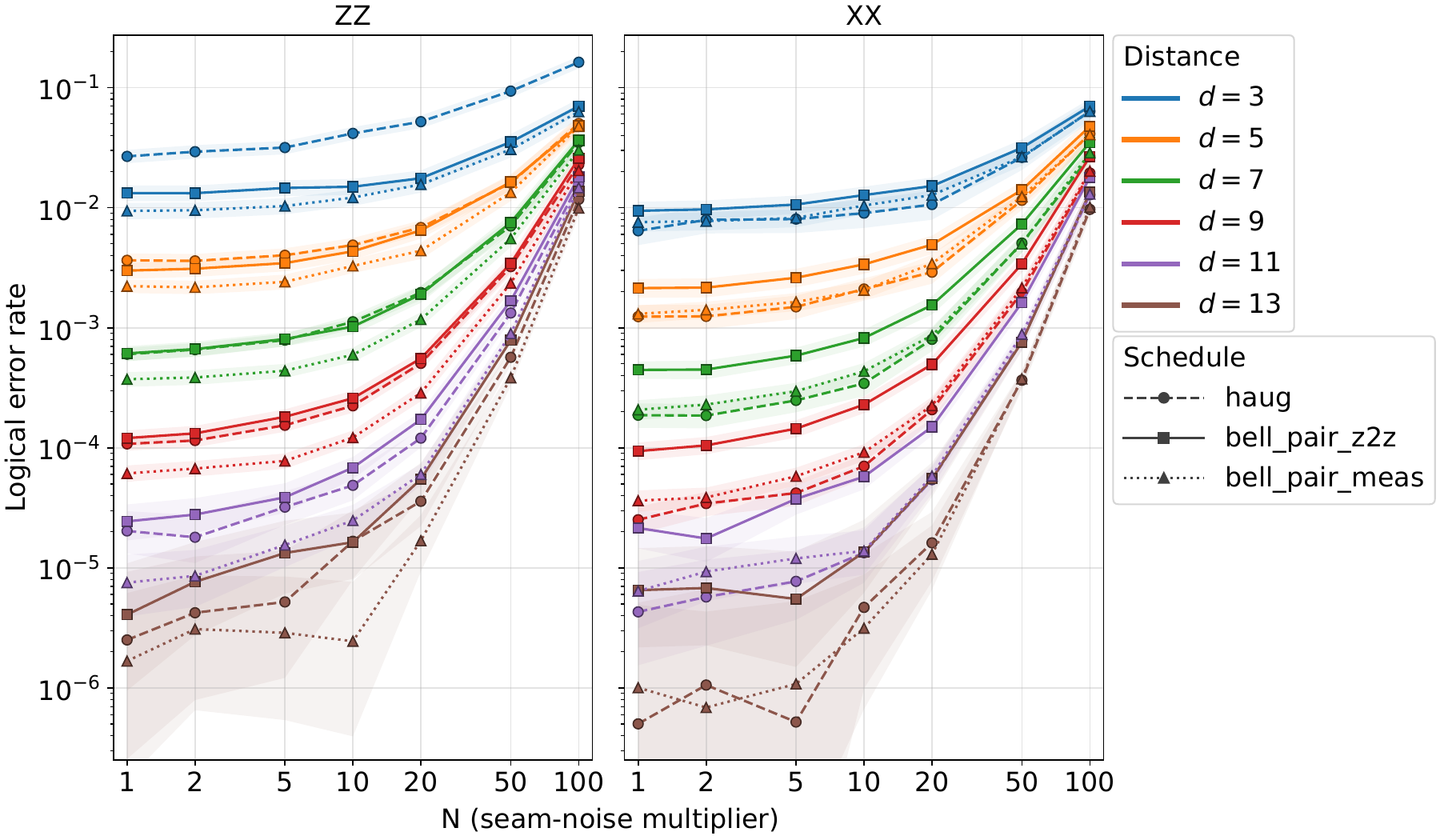}
  \caption{Comparison of the logical error rates of the methods with Bell pairs or Bell measurements. \texttt{haug} denotes the existing method in Ref.\,\cite{haug2025lattice}, which uses only Bell measurements. \texttt{bell\_pair\_z2z} and \texttt{bell\_pair\_meas} denote the proposed methods. Both are \texttt{z2z} hex-grid circuits; they correspond to the left and right circuits in Fig.~\ref{fig:interface}, respectively.}
  \label{fig:lers_bell}
\end{figure}

Next, we evaluated the logical error rates of inter-module lattice surgery using Bell pairs or Bell measurements. Figure~\ref{fig:lers_bell} shows the obtained results. In the figure, \texttt{haug} denotes the previous method in Ref.\,\cite{haug2025lattice}, which uses only Bell measurements. \texttt{bell\_pair\_z2z} and \texttt{bell\_pair\_meas} denote the proposed methods. Both are \texttt{z2z} hex-grid circuits; they correspond to the left and right circuits in Fig.~\ref{fig:interface}, respectively.

We see that \texttt{bell\_pair\_meas} performs best at all code distances. We believe this is because \texttt{bell\_pair\_meas} uses fewer ancilla qubits for interconnection, which helps reduce the effective error rates. \texttt{bell\_pair\_z2z} outperforms \texttt{haug} at small code distances because it preserves the full fault distance, whereas \texttt{haug} reduces it to $\lfloor (3d+2)/4 \rfloor$. On the other hand, \texttt{haug} becomes better at large code distances. We suspect that this is because the hex-grid schedule effectively increases the number of shortest logical-error patterns.

\subsection{Inter-Module TELS}
\begin{figure}[t]
  \centering
  \includegraphics[width=0.48\textwidth]{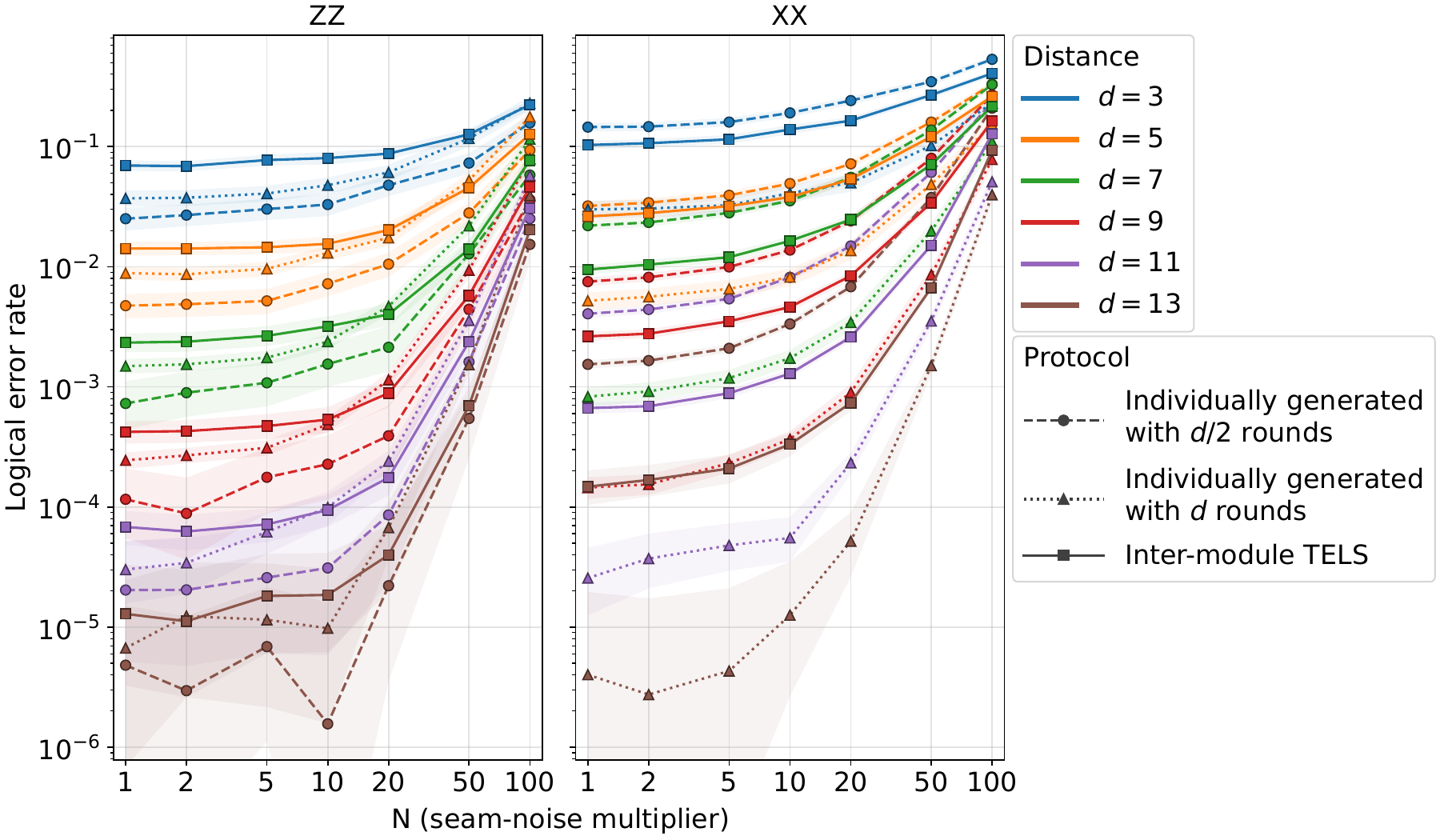}
  \caption{Logical error rates of inter-module TELS with $\lceil d/2 \rceil$ rounds in the Bell-pair generation circuit shown in Fig.~\ref{fig:inter_module_tels}, compared with the individual generation of Bell pairs with $\lceil d/2 \rceil$ rounds and $d$ rounds, where each method generates four Bell pairs. The circuits are implemented using the interface shown in Fig.~\ref{fig:interface}~(right). A logical error is defined as an event in which any logical ZZ (XX) observable is flipped.}
  \label{fig:lers_dover2}
\end{figure}

Finally, we tested the inter-module TELS by generating multiple Bell pairs with $\lceil d/2 \rceil$ rounds. Figure~\ref{fig:lers_dover2} compares the results with those of individual generation of Bell pairs. Here, both methods generate four Bell pairs, so a logical error is defined as an event in which any logical ZZ~(XX) observable is flipped. Both circuits use the interface shown in Fig.~\ref{fig:interface}~(right). 

We see that the total logical error rates are dominated by those for logical XX observables. This is because inter-module TELS uses an X-type metacheck detector, which becomes more sensitive as the number of generated Bell pairs increases, whereas individual generation with $\lceil d/2\rceil$ rounds simply reduces the time-like distance by reducing the number of rounds. 
We also observed that the proposed method shows higher logical error rates for the ZZ observable. Nevertheless, this is not a problem because the logical error rates of the XX observables are much higher, and the errors on the ZZ observables are negligible. Additionally, the proposed protocol has higher logical error rates than individual generation with $d$ rounds because the metacheck detector is large and therefore highly susceptible to errors, and there are additional shortest X-type errors in the TELS lattice-surgery paths. Note that we can suppress these errors by adding a constant number of rounds (even one additional round significantly improves the logical error rate) or by widening the lattice-surgery paths on the two sides that do not include the interface.

\begin{figure}[t]
  \centering
  \includegraphics[width=0.25\textwidth]{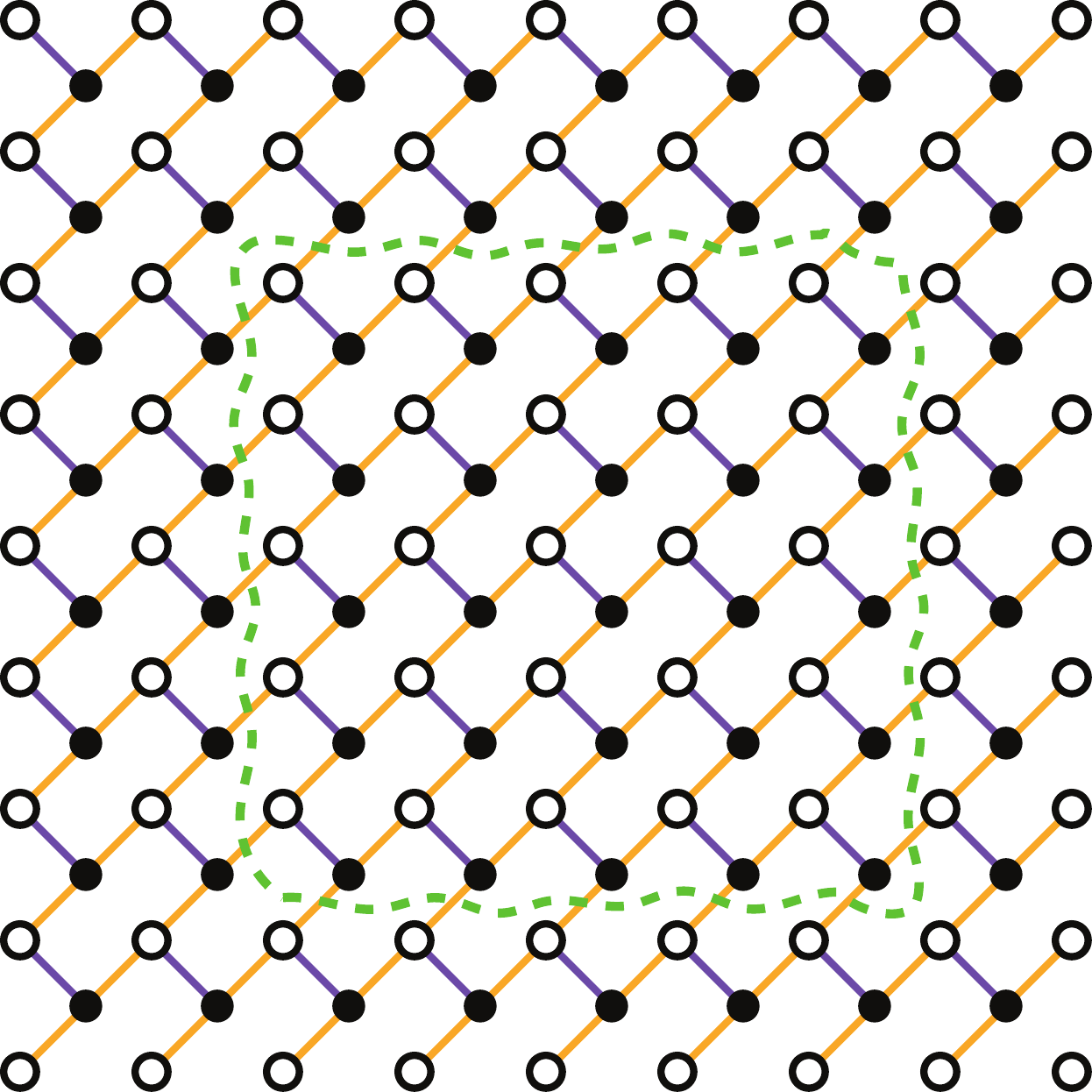}
  \caption{Cutout for each module, with $d$ noisy links per side ($d=5$).}
  \label{fig:cardinal_interface}
\end{figure} 

\section{Application to Boundary-Connected Surface Codes}
\label{sec:extension}

\subsection{Circuit Design}
So far, we have mainly considered inter-module communication between two surface-code patches via lattice surgery. In this section, we apply the hex-grid technique to boundary-connected surface codes, also known as modular hyperbolic surface codes~\cite{higgott2026low}. This can be done naturally by selecting suitable seams on the hex grid in the four cardinal directions, as shown in Fig.~\ref{fig:cardinal_interface}. This cutout clearly preserves the fault distance. 

\begin{figure}[t]
  \centering
  \includegraphics[width=0.45\textwidth]{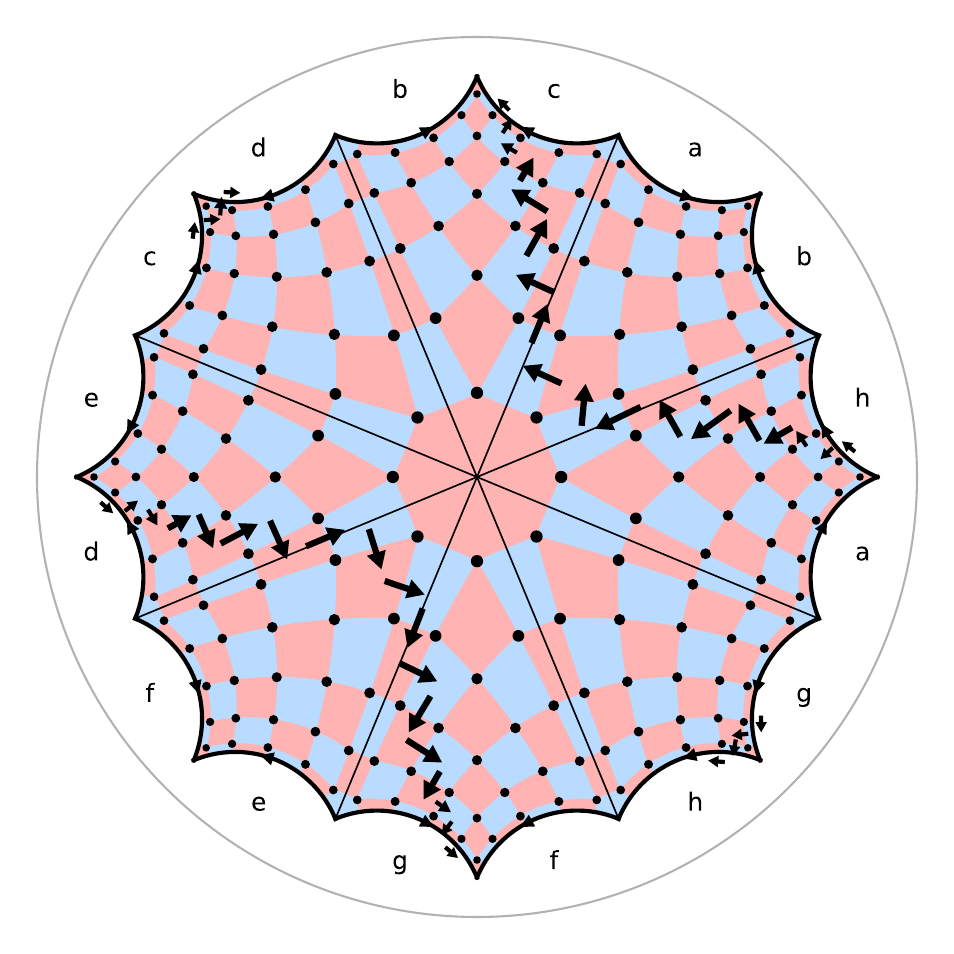}
  \caption{\{4,8\} surface with tile traversability. The arrows on the tiles represent the drift direction of each tile in the hex-grid circuit.}
  \label{fig:disc_genus3}
\end{figure}

We also found that this hex-grid implementation can measure not only square checks but also $4n$-gon checks for $n>1$ distributed across multiple modules. A technical challenge in implementing a surface with this scheme is preserving the orientation of modules. In the hex-grid implementation, every tile drifts horizontally or vertically, and these drifts should be consistent in every module. Therefore, to implement the hex-grid technique straightforwardly, the tiling must have a consistent assignment of drift directions. In other words, if we define left and right in a certain module, walk through the multiple modules and return to the original position, the left and right directions at that point must be the same as the original ones. We call this property \textit{tile traversability}. For example, the \{4,8\} surface shown in Fig.\,\ref{fig:disc_genus3} is tile traversable. The arrows on the tiles represent the drift direction of each tile in the hex-grid circuit. 

An advantage of our construction is that every check, including the $4n$-gon checks, is measured with four layers of CNOT gates, so we do not need to prepare GHZ states for high-weight checks. \href{https://algassert.com/crumble#circuit=Q(0.5,4.5)0;Q(0.5,5.5)1;Q(0.5,6.5)2;Q(0.5,8.5)3;Q(0.5,9.5)4;Q(0.5,10.5)5;Q(1,4)6;Q(1,5)7;Q(1,6)8;Q(1,8)9;Q(1,9)10;Q(1,10)11;Q(1.5,4.5)12;Q(1.5,5.5)13;Q(1.5,6.5)14;Q(1.5,8.5)15;Q(1.5,9.5)16;Q(1.5,10.5)17;Q(2,4)18;Q(2,5)19;Q(2,6)20;Q(2,8)21;Q(2,9)22;Q(2,10)23;Q(2.5,0.5)24;Q(2.5,1.5)25;Q(2.5,2.5)26;Q(2.5,4.5)27;Q(2.5,5.5)28;Q(2.5,6.5)29;Q(2.5,8.5)30;Q(2.5,9.5)31;Q(2.5,10.5)32;Q(3,1)33;Q(3,2)34;Q(3,3)35;Q(3,4)36;Q(3,5)37;Q(3,6)38;Q(3,8)39;Q(3,9)40;Q(3,10)41;Q(3.5,0.5)42;Q(3.5,1.5)43;Q(3.5,2.5)44;Q(3.5,11.5)45;Q(3.5,12.5)46;Q(3.5,13.5)47;Q(4,1)48;Q(4,2)49;Q(4,3)50;Q(4,12)51;Q(4,13)52;Q(4,14)53;Q(4.5,0.5)54;Q(4.5,1.5)55;Q(4.5,2.5)56;Q(4.5,11.5)57;Q(4.5,12.5)58;Q(4.5,13.5)59;Q(5,1)60;Q(5,2)61;Q(5,3)62;Q(5,12)63;Q(5,13)64;Q(5,14)65;Q(5.5,11.5)66;Q(5.5,12.5)67;Q(5.5,13.5)68;Q(6,12)69;Q(6,13)70;Q(6,14)71;Q(6.5,0.5)72;Q(6.5,1.5)73;Q(6.5,2.5)74;Q(7,1)75;Q(7,2)76;Q(7,3)77;Q(7.5,0.5)78;Q(7.5,1.5)79;Q(7.5,2.5)80;Q(7.5,11.5)81;Q(7.5,12.5)82;Q(7.5,13.5)83;Q(8,1)84;Q(8,2)85;Q(8,3)86;Q(8,12)87;Q(8,13)88;Q(8,14)89;Q(8.5,0.5)90;Q(8.5,1.5)91;Q(8.5,2.5)92;Q(8.5,11.5)93;Q(8.5,12.5)94;Q(8.5,13.5)95;Q(9,1)96;Q(9,2)97;Q(9,3)98;Q(9,12)99;Q(9,13)100;Q(9,14)101;Q(9.5,11.5)102;Q(9.5,12.5)103;Q(9.5,13.5)104;Q(10,12)105;Q(10,13)106;Q(10,14)107;Q(10.5,3.5)108;Q(10.5,4.5)109;Q(10.5,5.5)110;Q(11,3)111;Q(11,4)112;Q(11,5)113;Q(11,7)114;Q(11,8)115;Q(11,9)116;Q(11.5,3.5)117;Q(11.5,4.5)118;Q(11.5,5.5)119;Q(11.5,7.5)120;Q(11.5,8.5)121;Q(11.5,9.5)122;Q(12,3)123;Q(12,4)124;Q(12,5)125;Q(12,7)126;Q(12,8)127;Q(12,9)128;Q(12.5,3.5)129;Q(12.5,4.5)130;Q(12.5,5.5)131;Q(12.5,7.5)132;Q(12.5,8.5)133;Q(12.5,9.5)134;Q(13,3)135;Q(13,4)136;Q(13,5)137;Q(13,7)138;Q(13,8)139;Q(13,9)140;Q(13.5,7.5)141;Q(13.5,8.5)142;Q(13.5,9.5)143;POLYGON(0,0,1,0.25)12_27_28_13;POLYGON(0,0,1,0.25)1_13_14_2;POLYGON(0,0,1,0.25)34_49_50_35;POLYGON(0,0,1,0.25)48_60_61_49;POLYGON(0,0,1,0.25)75_84_85_76;POLYGON(0,0,1,0.25)85_97_98_86;POLYGON(0,0,1,0.25)111_123_124_112;POLYGON(0,0,1,0.25)124_136_137_125;POLYGON(0,0,1,0.25)114_126_127_115;POLYGON(0,0,1,0.25)127_139_140_128;POLYGON(0,0,1,0.25)3_15_16_4;POLYGON(0,0,1,0.25)16_31_32_17;POLYGON(0,0,1,0.25)45_57_58_46;POLYGON(0,0,1,0.25)58_67_68_59;POLYGON(0,0,1,0.25)82_94_95_83;POLYGON(0,0,1,0.25)93_102_103_94;POLYGON(1,0,0,0.25)0_12_13_1;POLYGON(1,0,0,0.25)13_28_29_14;POLYGON(1,0,0,0.25)33_48_49_34;POLYGON(1,0,0,0.25)49_61_62_50;POLYGON(1,0,0,0.25)76_85_86_77;POLYGON(1,0,0,0.25)84_96_97_85;POLYGON(1,0,0,0.25)123_135_136_124;POLYGON(1,0,0,0.25)112_124_125_113;POLYGON(1,0,0,0.25)126_138_139_127;POLYGON(1,0,0,0.25)115_127_128_116;POLYGON(1,0,0,0.25)15_30_31_16;POLYGON(1,0,0,0.25)4_16_17_5;POLYGON(1,0,0,0.25)57_66_67_58;POLYGON(1,0,0,0.25)46_58_59_47;POLYGON(1,0,0,0.25)81_93_94_82;POLYGON(1,0,0,0.25)94_103_104_95;TICK;R_43_56_44_55_79_92_80_91_117_130_118_129_132_120_133_121_99_87_100_88_63_51_52_64_23_22_10_11_19_7_8_20_122_141_134_142_119_131_109_108_74_73_78_90_54_42_38_37_105_106_36_21_40_41_39_69_70_110_72_143_71_25_26_24_6_18_53_65_9_107_101_89;MARKZ(0)122_38;MARKZ(1)105_26;MARKZ(2)53_90;MARKZ(3)131_9;TICK;H_141_133_120_117_130_119_92_79_90_74_55_44_19_8_10_23_51_64_88_99_106_109_36_21_40_69_143_122_38_72_25_42_6_53_71_101;TICK;CX_141_138_133_127_115_121_120_114_130_136_119_125_135_129_124_118_117_123_137_131_111_108_86_80_109_112_92_98_79_85_76_73_97_91_84_78_90_96_55_61_62_56_49_43_44_50_36_27_28_37_19_13_14_20_8_2_1_7_16_22_5_11_23_17_10_4_21_15_3_9_30_39_57_63_32_41_40_31_51_45_64_58_46_52_69_66_67_70_88_82_81_87_94_100_99_93_143_140_139_142_128_134_113_110_122_116_74_77_38_29_126_132_72_75_35_26_25_34_33_24_42_48_60_54_12_18_6_0_71_68_59_65_53_47_106_103_102_105_104_107_101_95_83_89;TICK;CX_141_139_138_132_133_128_127_121_120_115_140_134_125_118_130_124_136_129_114_131_117_111_119_113_112_108_77_80_109_86_92_97_85_91_79_84_74_76_75_78_61_73_55_60_50_56_44_49_34_43_27_37_19_28_36_35_13_20_38_62_8_14_0_7_21_30_15_22_10_16_4_11_2_9_29_39_66_63_31_41_23_32_40_57_58_52_51_46_64_59_69_67_82_70_88_83_99_94_103_100_93_87_122_81_143_102_116_110_90_135_72_137_25_33_98_26_96_24_42_1_48_54_6_12_17_18_68_65_71_3_53_5_106_104_47_107_45_105_95_89_101_126_123_142;TICK;CX_132_127_126_120_121_116_128_122_139_133_142_140_131_125_129_123_115_119_124_117_118_112_137_130_108_98_113_109_80_85_86_92_91_96_84_90_76_79_73_75_62_74_56_61_49_55_43_48_35_44_37_50_12_19_28_38_20_29_7_13_1_8_9_15_14_21_22_31_16_23_11_17_3_10_67_64_63_58_57_51_41_45_30_40_52_47_81_69_70_68_94_88_87_82_100_95_102_99_134_93_110_77_39_66_78_136_26_34_33_42_97_25_54_2_24_0_18_27_5_6_32_36_59_53_65_4_105_103_46_106_104_101_89_114_107_138_135_141_111_143_83_71_60_72;TICK;CX_132_126_114_120_127_133_121_115_142_139_116_122_131_137_125_119_129_135_118_124_136_130_123_117_108_111_112_109_80_86_98_92_85_79_78_84_91_97_96_90_73_76_77_74_61_55_43_49_56_62_50_44_48_42_54_60_37_28_13_19_20_14_29_38_2_8_7_1_9_3_15_21_22_16_11_5_17_23_4_10_58_64_45_51_41_32_31_40_63_57_52_46_66_69_70_67_82_88_100_94_87_81_93_99_134_128_110_113_39_30_27_36_75_72_26_35_34_25_24_33_18_12_0_6_68_71_65_59_47_53_103_106_105_102_107_104_95_101_89_83_138_141_140_143;TICK;H_39_110_121_132_134_142_118_131_129_108_80_91_73_56_43_54_7_20_37_22_11_9_41_63_52_70_87_100_105_78_26_24_18_65_89_107;TICK;M_43_56_44_55_79_92_80_91_117_130_118_129_132_120_133_121_99_87_100_88_63_51_52_64_23_22_10_11_19_7_8_20_122_141_134_142_119_131_109_108_74_73_78_90_54_42_38_37_105_106_36_9_21_40_41_39_69_70_110_72_26_25_24_6_18_65_53_71_107_101_89_143;MARKZ(0)110_39;MARKZ(1)143_36;MARKZ(2)107_24;MARKZ(3)72_71;TICK;M_11;R_43_56_44_55_79_92_80_91_117_130_118_129_132_120_133_121_99_87_100_88_63_51_52_64_23_22_10_19_7_8_20_122_141_134_142_119_131_109_108_74_73_78_90_54_42_38_37_105_106_36_9_21_40_41_39_69_70_110_72_24_25_26_18_6_65_53_71_107_101_89_143;MARKZ(0)110_39;MARKZ(1)143_36;MARKZ(2)24_107;MARKZ(3)72_71;TICK;H_39_110_121_132_134_142_118_131_129_108_80_91_73_56_43_54_7_20_37_22_11_9_41_63_52_70_87_100_105_78_26_24_18_65_107_89;TICK;CX_125_119_121_115_127_133_134_128_142_139_110_113_132_126_114_120_136_130_118_124_129_135_123_117_131_137_112_109_98_92_80_86_85_79_91_97_77_74_56_62_43_49_61_55_50_44_75_72_13_19_2_8_20_14_37_28_7_1_11_5_17_23_4_10_15_21_22_16_45_51_39_30_58_64_63_57_52_46_100_94_87_81_93_99_82_88_70_67_68_71_66_69_108_111_73_76_29_38_27_36_41_32_31_40_9_3_116_122_140_143_54_60_48_42_78_84_96_90_26_35_34_25_24_33_18_12_0_6_65_59_47_53_107_104_103_106_105_102_95_101_89_83_138_141;TICK;CX_115_119_121_116_139_133_142_140_113_109_132_127_126_120_131_125_137_130_118_112_124_117_129_123_110_77_86_92_108_98_80_85_76_79_91_96_62_74_56_61_49_55_43_48_35_44_73_75_60_72_37_50_28_38_20_29_7_13_1_8_12_19_22_31_14_21_9_15_3_10_16_23_11_17_57_51_41_45_39_66_30_40_63_58_52_47_67_64_81_69_70_68_87_82_94_88_100_95_102_99_83_71_134_93_128_122_33_42_84_90_78_136_26_34_97_25_54_2_24_0_18_27_32_36_5_6_59_53_65_4_105_103_46_106_104_101_89_114_107_138_135_141_111_143;TICK;CX_119_113_140_134_133_128_116_110_127_121_120_115_138_132_125_118_130_124_136_129_117_111_114_131_109_86_112_108_92_97_85_91_77_80_79_84_74_76_50_56_44_49_34_43_55_60_61_73_27_37_38_62_19_28_13_20_8_14_0_7_21_30_15_22_10_16_4_11_23_32_2_9_31_41_51_46_40_57_58_52_64_59_66_63_69_67_82_70_93_87_99_94_103_100_88_83_122_81_29_39_36_35_143_102_48_54_75_78_90_135_72_137_25_33_98_26_96_24_42_1_6_12_17_18_68_65_71_3_53_5_45_105_106_104_47_107_95_89_101_126_141_139_123_142;TICK;CX_119_125_133_127_128_134_113_110_115_121_120_114_126_132_137_131_130_136_124_118_135_129_117_123_109_112_111_108_92_98_86_80_79_85_97_91_74_77_76_73_72_75_28_37_55_61_62_56_38_29_14_20_19_13_8_2_1_7_21_15_16_22_5_11_23_17_10_4_3_9_32_41_51_45_30_39_40_31_57_63_64_58_46_52_67_70_69_66_88_82_81_87_94_100_99_93_71_68_122_116_36_27_143_140_42_48_90_96_84_78_44_50_25_34_49_43_33_24_35_26_60_54_12_18_6_0_59_65_53_47_104_107_106_103_102_105_101_95_83_89_139_142_141_138;TICK;H_141_133_120_117_130_119_92_79_90_74_55_42_44_19_8_10_23_51_64_88_99_106_109_36_21_40_69_143_122_38_72_101_53_71_6_25;TICK;M_43_56_44_55_79_92_80_91_117_130_118_129_132_120_133_121_99_87_100_88_63_51_52_64_23_22_10_11_19_7_8_20_122_141_134_142_119_131_109_108_74_73_78_90_54_42_38_37_105_106_36_9_21_40_41_39_69_70_110_72_71_143_107_101_89_65_53_18_6_24_25_26;MARKZ(0)122_38;MARKZ(1)26_105;MARKZ(2)53_90;MARKZ(3)9_131;DT(3.5,2.5,0)rec[-72]_rec[-143];DT(3,6,0)rec[-71]_rec[-99];DT(4.5,2.5,0)rec[-70]_rec[-144];DT(6.5,1.5,0)rec[-69]_rec[-104];DT(8.5,1.5,0)rec[-68]_rec[-138];DT(2.5,2.5,0)rec[-67]_rec[-85];DT(10.5,4.5,0)rec[-66]_rec[-107];DT(8.5,2.5,0)rec[-65]_rec[-140];DT(13.5,8.5,0)rec[-64]_rec[-110];DT(12.5,3.5,0)rec[-63]_rec[-134];DT(12.5,4.5,0)rec[-62]_rec[-136];DT(8.5,0.5,0)rec[-61]_rec[-102];DT(9,14,0)rec[-60]_rec[-76];DT(12.5,5.5,0)rec[-59]_rec[-108];DT(11.5,8.5,0)rec[-58]_rec[-130];DT(11.5,7.5,0)rec[-57]_rec[-132];DT(8,12,0)rec[-56]_rec[-128];DT(11.5,9.5,0)rec[-55]_rec[-113];DT(9,12,0)rec[-54]_rec[-129];DT(6,13,0)rec[-53]_rec[-88];DT(3,9,0)rec[-52]_rec[-92];DT(10,12,0)rec[-51]_rec[-97];DT(4,12,0)rec[-50]_rec[-124];DT(4,13,0)rec[-49]_rec[-123];DT(2,4,0)rec[-48]_rec[-81];DT(1,9,0)rec[-47]_rec[-119];DT(1,9,1)rec[-46];DT(4,14,0)rec[-45]_rec[-79];DT(2,6,0)rec[-44]_rec[-114];DT(3.5,0.5,0)rec[-43]_rec[-100];DT(1,8,0)rec[-42]_rec[-94];DT(1,6,0)rec[-41]_rec[-115];DT(12.5,7.5,0)rec[-39]_rec[-133];DT(12.5,8.5,0)rec[-38]_rec[-131];DT(13.5,7.5,0)rec[-37]_rec[-112];DT(11.5,4.5,0)rec[-36]_rec[-135];DT(10.5,3.5,0)rec[-34]_rec[-106];DT(11.5,3.5,0)rec[-33]_rec[-137];DT(7.5,2.5,0)rec[-32]_rec[-139];DT(6.5,2.5,0)rec[-31]_rec[-105];DT(7.5,1.5,0)rec[-30]_rec[-141];DT(4.5,1.5,0)rec[-28]_rec[-142];DT(4.5,0.5,0)rec[-27]_rec[-101];DT(10.5,5.5,0)rec[-26]_rec[-40]_rec[-87]_rec[-90];DT(2,5,0)rec[-25]_rec[-117];DT(9,13,0)rec[-23]_rec[-127];DT(3,5,0)rec[-22]_rec[-98];DT(6,14,0)rec[-21]_rec[-35]_rec[-78]_rec[-86];DT(2,9,0)rec[-20]_rec[-120];DT(3,10,0)rec[-19]_rec[-91];DT(2,10,0)rec[-18]_rec[-121];DT(2,8,0)rec[-17]_rec[-93];DT(5,12,0)rec[-16]_rec[-125];DT(6,12,0)rec[-15]_rec[-89];DT(11.5,5.5,0)rec[-14]_rec[-109];DT(7.5,0.5,0)rec[-13]_rec[-103];DT(5,14,0)rec[-12]_rec[-80];DT(12.5,9.5,0)rec[-11]_rec[-111];DT(10,13,0)rec[-10]_rec[-96];DT(8,14,0)rec[-9]_rec[-75];DT(8,13,0)rec[-8]_rec[-126];DT(5,13,0)rec[-7]_rec[-122];DT(10,14,0)rec[-6]_rec[-29]_rec[-77]_rec[-83];DT(1,4,0)rec[-5]_rec[-82];DT(1,5,0)rec[-4]_rec[-116];DT(2.5,1.5,0)rec[-3]_rec[-84];DT(3.5,1.5,0)rec[-2]_rec[-145];DT(13.5,9.5,0)rec[-1]_rec[-24]_rec[-74]_rec[-95]}{The circuit with an octagonal check is available in Crumble.}  We can naturally extend this to $4n$-gon stabilizers by adding the measurement outcomes of the additional measure qubits in a way similar to that for the octagonal stabilizer.  We have also constructed a circuit that uses both Bell pairs and Bell measurements. The octagonal detectors remain measurable in this circuit. \href{https://algassert.com/crumble#circuit=Q(0,4)0;Q(0,5)1;Q(0,6)2;Q(0,8)3;Q(0,9)4;Q(0,10)5;Q(0.5,4.5)6;Q(0.5,5.5)7;Q(0.5,6.5)8;Q(0.5,8.5)9;Q(0.5,9.5)10;Q(0.5,10.5)11;Q(1,4)12;Q(1,5)13;Q(1,6)14;Q(1,7)15;Q(1,8)16;Q(1,9)17;Q(1,10)18;Q(1,11)19;Q(1.5,4.5)20;Q(1.5,5.5)21;Q(1.5,6.5)22;Q(1.5,8.5)23;Q(1.5,9.5)24;Q(1.5,10.5)25;Q(2,4)26;Q(2,5)27;Q(2,6)28;Q(2,7)29;Q(2,8)30;Q(2,9)31;Q(2,10)32;Q(2,11)33;Q(2.5,0.5)34;Q(2.5,1.5)35;Q(2.5,2.5)36;Q(2.5,3.5)37;Q(2.5,4.5)38;Q(2.5,5.5)39;Q(2.5,6.5)40;Q(2.5,8.5)41;Q(2.5,9.5)42;Q(2.5,10.5)43;Q(3,1)44;Q(3,2)45;Q(3,3)46;Q(3,4)47;Q(3,5)48;Q(3,6)49;Q(3,7)50;Q(3,8)51;Q(3,9)52;Q(3,10)53;Q(3,11)54;Q(3,12)55;Q(3,13)56;Q(3,14)57;Q(3.5,0.5)58;Q(3.5,1.5)59;Q(3.5,2.5)60;Q(3.5,3.5)61;Q(3.5,11.5)62;Q(3.5,12.5)63;Q(3.5,13.5)64;Q(4,1)65;Q(4,2)66;Q(4,3)67;Q(4,11)68;Q(4,12)69;Q(4,13)70;Q(4,14)71;Q(4.5,0.5)72;Q(4.5,1.5)73;Q(4.5,2.5)74;Q(4.5,3.5)75;Q(4.5,11.5)76;Q(4.5,12.5)77;Q(4.5,13.5)78;Q(5,1)79;Q(5,2)80;Q(5,3)81;Q(5,11)82;Q(5,12)83;Q(5,13)84;Q(5,14)85;Q(5.5,0.5)86;Q(5.5,1.5)87;Q(5.5,2.5)88;Q(5.5,11.5)89;Q(5.5,12.5)90;Q(5.5,13.5)91;Q(6,11)92;Q(6,12)93;Q(6,13)94;Q(6,14)95;Q(6.5,0.5)96;Q(6.5,1.5)97;Q(6.5,2.5)98;Q(6.5,3.5)99;Q(7,1)100;Q(7,2)101;Q(7,3)102;Q(7,12)103;Q(7,13)104;Q(7,14)105;Q(7.5,0.5)106;Q(7.5,1.5)107;Q(7.5,2.5)108;Q(7.5,3.5)109;Q(7.5,11.5)110;Q(7.5,12.5)111;Q(7.5,13.5)112;Q(8,1)113;Q(8,2)114;Q(8,3)115;Q(8,11)116;Q(8,12)117;Q(8,13)118;Q(8,14)119;Q(8.5,0.5)120;Q(8.5,1.5)121;Q(8.5,2.5)122;Q(8.5,3.5)123;Q(8.5,11.5)124;Q(8.5,12.5)125;Q(8.5,13.5)126;Q(9,1)127;Q(9,2)128;Q(9,3)129;Q(9,11)130;Q(9,12)131;Q(9,13)132;Q(9,14)133;Q(9.5,0.5)134;Q(9.5,1.5)135;Q(9.5,2.5)136;Q(9.5,11.5)137;Q(9.5,12.5)138;Q(9.5,13.5)139;Q(10,11)140;Q(10,12)141;Q(10,13)142;Q(10,14)143;Q(10.5,2.5)144;Q(10.5,3.5)145;Q(10.5,4.5)146;Q(10.5,5.5)147;Q(10.5,7.5)148;Q(10.5,8.5)149;Q(10.5,9.5)150;Q(11,3)151;Q(11,4)152;Q(11,5)153;Q(11,7)154;Q(11,8)155;Q(11,9)156;Q(11.5,2.5)157;Q(11.5,3.5)158;Q(11.5,4.5)159;Q(11.5,5.5)160;Q(11.5,6.5)161;Q(11.5,7.5)162;Q(11.5,8.5)163;Q(11.5,9.5)164;Q(12,3)165;Q(12,4)166;Q(12,5)167;Q(12,7)168;Q(12,8)169;Q(12,9)170;Q(12.5,2.5)171;Q(12.5,3.5)172;Q(12.5,4.5)173;Q(12.5,5.5)174;Q(12.5,6.5)175;Q(12.5,7.5)176;Q(12.5,8.5)177;Q(12.5,9.5)178;Q(13,3)179;Q(13,4)180;Q(13,5)181;Q(13,7)182;Q(13,8)183;Q(13,9)184;Q(13.5,3.5)185;Q(13.5,4.5)186;Q(13.5,5.5)187;Q(13.5,6.5)188;Q(13.5,7.5)189;Q(13.5,8.5)190;Q(13.5,9.5)191;POLYGON(0,0,1,0.25)20_38_39_21;POLYGON(0,0,1,0.25)7_21_22_8;POLYGON(0,0,1,0.25)45_66_67_46;POLYGON(0,0,1,0.25)65_79_80_66;POLYGON(0,0,1,0.25)100_113_114_101;POLYGON(0,0,1,0.25)114_128_129_115;POLYGON(0,0,1,0.25)151_165_166_152;POLYGON(0,0,1,0.25)166_180_181_167;POLYGON(0,0,1,0.25)154_168_169_155;POLYGON(0,0,1,0.25)169_183_184_170;POLYGON(0,0,1,0.25)9_23_24_10;POLYGON(0,0,1,0.25)24_42_43_25;POLYGON(0,0,1,0.25)62_76_77_63;POLYGON(0,0,1,0.25)77_90_91_78;POLYGON(0,0,1,0.25)111_125_126_112;POLYGON(0,0,1,0.25)124_137_138_125;POLYGON(1,0,0,0.25)6_20_21_7;POLYGON(1,0,0,0.25)21_39_40_22;POLYGON(1,0,0,0.25)44_65_66_45;POLYGON(1,0,0,0.25)66_80_81_67;POLYGON(1,0,0,0.25)101_114_115_102;POLYGON(1,0,0,0.25)113_127_128_114;POLYGON(1,0,0,0.25)165_179_180_166;POLYGON(1,0,0,0.25)152_166_167_153;POLYGON(1,0,0,0.25)168_182_183_169;POLYGON(1,0,0,0.25)155_169_170_156;POLYGON(1,0,0,0.25)23_41_42_24;POLYGON(1,0,0,0.25)10_24_25_11;POLYGON(1,0,0,0.25)76_89_90_77;POLYGON(1,0,0,0.25)63_77_78_64;POLYGON(1,0,0,0.25)110_124_125_111;POLYGON(1,0,0,0.25)125_138_139_126;TICK;R_59_74_60_73_107_122_108_121_158_173_159_172_176_162_177_163_131_117_132_118_83_69_70_84_32_31_17_18_27_13_14_28_164_189_178_190_174_146_145_98_97_106_120_72_58_49_48_141_142_47_30_52_53_51_93_94_147_96_191_35_36_34_12_26_71_85_143_133_119_148_149_160_150_123_109_99_29_15_16_86_87_88_37_61_75_68_82_92_116_130_140_103_104_105_50_157_171_144_185_186_187_1_2_0_136_135_4_5_95_3_55_56_57_175_161_19_33_134_188_54;MARKZ(0)150_164_92_50_49_99;MARKZ(1)174_187_16_3_86_105;MARKZ(2)134_120_71_57_0_188;MARKZ(3)140_141_36_37_144_54;TICK;H_189_177_162_158_173_122_107_120_73_60_27_14_17_32_69_84_118_131_142_146_47_30_52_93_191_164_49_96_35_58_12_95_133_160_148_150_123_99_98_87_61_15_50_68_104_130_92_157_186_2_0_136_134_4_71_55_57_161_33_188;TICK;CX_148_174_150_147_146_109_87_97_49_75_47_37_15_16_50_51_52_82_104_94_164_116_191_140_157_190_120_185_96_187_58_1_136_36_134_34_71_5_95_3_55_141_57_143_133_175_33_26;TICK;CX_189_182_177_169_155_163_162_154_173_180_160_167_179_172_166_159_158_165_181_174_151_145_115_108_146_152_122_129_107_114_101_97_128_121_113_106_120_127_73_80_81_74_66_59_60_67_47_38_39_48_27_21_22_28_14_8_7_13_24_31_11_18_32_25_17_10_30_23_9_16_41_51_76_83_43_53_52_42_69_62_84_77_63_70_93_89_90_94_118_111_110_117_125_132_131_124_191_184_183_190_170_178_153_147_164_156_98_102_49_40_168_176_96_100_46_36_35_45_44_34_58_65_79_72_20_26_12_6_95_91_78_85_71_64_142_138_137_141_139_143_133_126_112_119;TICK;CX_189_183_182_176_177_170_169_163_162_155_184_178_167_159_173_166_180_172_158_151_160_153_152_145_102_108_122_128_114_121_107_113_98_101_100_106_73_79_67_74_60_66_45_59_38_48_27_39_21_28_14_22_6_13_30_41_23_31_17_24_10_18_89_83_42_53_32_43_77_70_69_63_84_78_93_90_118_112_131_125_138_132_124_117_35_44_65_72_12_20_91_85_142_139_126_119_154_148_156_150_109_115_80_87_75_81_37_46_8_15_40_50_82_76_111_104_116_110_140_137_165_157_185_179_187_181_1_7_129_136_127_134_5_11_3_9_62_55_64_57_175_168_25_33;TICK;CX_176_169_168_162_163_156_170_164_183_177_190_184_174_167_172_165_166_158_159_152_181_173_153_146_108_114_115_122_121_127_113_120_101_107_97_100_74_80_66_73_59_65_46_60_20_27_39_49_28_40_13_21_7_14_16_23_31_42_24_32_18_25_9_17_90_84_83_77_76_69_41_52_70_64_94_91_125_118_117_111_132_126_137_131_36_45_44_58_26_38_78_71_141_138_139_133_155_149_123_129_99_102_79_86_61_67_22_29_92_89_68_62_112_105_110_103_130_124_179_171_151_144_186_180_0_6_2_8_128_135_4_10_63_56_188_182_161_154_11_19_43_54_81_88;TICK;CX_176_168_154_162_169_177_163_155_190_183_156_164_174_181_167_160_172_179_159_166_180_173_165_158_145_151_152_146_108_115_129_122_114_107_106_113_121_128_127_120_97_101_102_98_80_73_59_66_74_81_67_60_65_58_72_79_48_39_21_27_28_22_40_49_8_14_13_7_16_9_23_30_31_24_18_11_25_32_10_17_77_84_62_69_53_43_42_52_83_76_70_63_89_93_94_90_111_118_132_125_117_110_124_131_178_170_147_153_51_41_38_47_100_96_36_46_45_35_34_44_26_20_6_12_91_95_85_78_64_71_138_142_141_137_143_139_126_133_119_112_182_189_184_191;TICK;CX_149_160_145_123_147_99_88_98_86_96_48_61_29_30_53_68_51_92_105_95_103_93_178_130_171_189_144_191_106_186_34_0_72_2_135_35_85_4_56_142_143_188_119_161_19_12_54_47;TICK;H_51_147_163_176_190_159_174_172_145_108_121_97_74_59_72_13_28_48_31_18_16_53_83_70_94_117_132_141_106_36_34_26_85_119_143_149_109_88_86_37_29_82_105_178_140_75_103_116_171_144_187_1_135_3_56_175_54_19_5_185;TICK;M_59_74_60_73_107_122_108_121_158_173_159_172_176_162_177_163_131_117_132_118_83_69_70_84_32_31_17_18_27_13_14_28_164_189_178_190_160_174_146_145_98_97_106_120_72_58_49_48_141_142_47_16_30_52_53_51_93_94_147_36_35_34_12_26_85_71_95_143_133_119_191_149_148_150_99_109_123_96_86_37_61_75_29_15_50_68_82_92_87_88_103_104_105_116_130_140_185_186_187_144_157_171_134_135_136_3_4_5_55_56_57_161_175_188_19_33_54_0_1_2;MARKZ(0)103_116_147_88_75_51;MARKZ(1)96_15_95_161_148_2;MARKZ(2)5_34_143_185_171_19;MARKZ(3)136_123_191_68_55_47;TICK;M_18;R_59_74_60_73_107_122_108_121_158_173_159_172_176_162_177_163_131_117_132_118_83_69_70_84_32_31_17_27_13_14_28_164_189_178_190_160_174_146_145_98_97_106_120_72_58_49_48_141_142_47_16_30_52_53_51_93_94_147_34_35_36_26_12_85_71_95_143_133_119_191_148_149_150_99_109_123_96_86_87_88_37_61_75_15_29_50_68_82_103_104_105_116_130_140_185_186_187_144_157_171_134_135_136_3_4_5_55_56_57_161_175_188_19_33_54_92_0_1_2;MARKZ(0)147_116_103_51_75_88;MARKZ(1)96_161_148_95_15_2;MARKZ(2)185_171_34_5_143_19;MARKZ(3)55_47_123_136_191_68;TICK;H_51_147_163_176_178_190_159_174_172_145_108_121_97_74_59_72_13_28_48_31_18_16_53_83_70_94_117_132_141_106_36_34_26_85_143_119_149_109_86_88_75_37_29_82_105_116_150_140_103_144_185_187_1_135_3_5_56_175_54_19_171;TICK;CX_149_160_145_123_147_99_88_98_86_96_48_61_29_30_51_92_53_68_105_95_103_93_178_130_144_191_171_189_106_186_72_2_34_0_135_35_85_4_56_142_119_161_143_188_54_47_19_12;TICK;CX_167_160_163_155_169_177_178_170_190_183_147_153_176_168_154_162_180_173_159_166_172_179_165_158_174_181_152_146_129_122_108_115_114_107_121_128_102_98_74_81_59_66_80_73_67_60_100_96_21_27_8_14_28_22_48_39_13_7_18_11_25_32_10_17_23_30_31_24_62_69_51_41_77_84_83_76_70_63_132_125_117_110_124_131_111_118_94_90_91_95_89_93_145_151_97_101_40_49_38_47_53_43_42_52_16_9_156_164_184_191_72_79_65_58_106_113_127_120_36_46_45_35_34_44_26_20_6_12_85_78_64_71_143_139_138_142_141_137_126_133_119_112_182_189;TICK;CX_163_156_183_177_190_184_153_146_176_169_168_162_174_167_181_173_159_152_166_158_172_165_115_122_108_114_101_107_121_127_74_80_66_73_59_65_46_60_97_100_39_49_28_40_13_21_7_14_20_27_31_42_16_23_9_17_24_32_18_25_76_69_41_52_83_77_70_64_90_84_94_91_117_111_125_118_132_126_137_131_170_164_44_58_113_120_36_45_26_38_78_71_141_138_139_133_155_149_123_129_99_102_79_86_61_67_22_29_92_89_68_62_110_103_112_105_130_124_179_171_151_144_186_180_0_6_128_135_2_8_4_10_63_56_188_182_161_154_43_54_11_19_81_88;TICK;CX_160_153_184_178_177_170_169_163_162_155_182_176_167_159_173_166_180_172_158_151_152_145_122_128_114_121_102_108_107_113_98_101_67_74_60_66_45_59_73_79_38_48_27_39_21_28_14_22_6_13_30_41_23_31_17_24_10_18_32_43_42_53_69_63_77_70_84_78_89_83_93_90_124_117_131_125_138_132_118_112_65_72_100_106_35_44_12_20_91_85_142_139_126_119_189_183_156_150_154_148_109_115_80_87_75_81_37_46_8_15_82_76_111_104_116_110_140_137_165_157_187_181_185_179_1_7_127_134_129_136_5_11_3_9_64_57_62_55_175_168_25_33_40_50;TICK;CX_160_167_177_169_170_178_153_147_155_163_162_154_168_176_181_174_173_180_166_159_179_172_158_165_146_152_151_145_122_129_115_108_107_114_128_121_98_102_101_97_96_100_39_48_73_80_81_74_49_40_22_28_27_21_14_8_7_13_30_23_24_31_11_18_32_25_17_10_9_16_43_53_69_62_41_51_52_42_76_83_84_77_63_70_90_94_93_89_118_111_110_117_125_132_131_124_95_91_164_156_47_38_191_184_58_65_120_127_113_106_60_67_35_45_66_59_44_34_46_36_79_72_20_26_12_6_78_85_71_64_139_143_142_138_137_141_133_126_112_119_183_190_189_182;TICK;CX_150_147_148_174_146_109_87_97_49_75_47_37_15_16_50_51_52_82_104_94_191_140_164_116_157_190_96_187_120_185_58_1_134_34_136_36_95_3_71_5_57_143_55_141_133_175_33_26;TICK;H_189_177_162_158_173_160_122_107_120_98_73_58_60_27_14_17_32_69_84_118_131_142_146_47_30_52_93_191_164_49_96_133_71_95_12_35_148_150_123_99_87_61_15_50_68_92_104_130_157_186_2_136_0_4_57_55_161_33_134_188;TICK;M_59_74_60_73_107_122_108_121_158_173_159_172_176_162_177_163_131_117_132_118_83_69_70_84_32_31_17_18_27_13_14_28_164_189_178_190_160_174_146_145_98_97_106_120_72_58_49_48_141_142_47_16_30_52_53_51_93_94_147_96_95_191_143_133_119_85_71_26_34_35_36_148_149_150_99_109_123_86_87_88_75_61_37_116_130_140_68_82_92_187_185_186_144_157_171_135_134_136_0_1_2_3_4_5_55_56_57_161_175_188_19_33_54_15_29_50_103_104_105_12;MARKZ(0)99_49_92_164_150_50;MARKZ(1)174_187_86_105_3_16;MARKZ(2)188_134_120_71_57_0;MARKZ(3)140_141_144_36_54_37;DT(3.5,2.5,0)rec[-120]_rec[-239];DT(4.5,2.5,0)rec[-118]_rec[-240];DT(8.5,1.5,0)rec[-116]_rec[-234];DT(8.5,2.5,0)rec[-113]_rec[-236];DT(12.5,3.5,0)rec[-111]_rec[-230];DT(12.5,4.5,0)rec[-110]_rec[-232];DT(11.5,8.5,0)rec[-106]_rec[-226];DT(11.5,7.5,0)rec[-105]_rec[-228];DT(8,12,0)rec[-104]_rec[-224];DT(9,12,0)rec[-102]_rec[-225];DT(4,12,0)rec[-98]_rec[-220];DT(4,13,0)rec[-97]_rec[-219];DT(1,9,0)rec[-95]_rec[-215];DT(1,9,1)rec[-94];DT(2,6,0)rec[-92]_rec[-210];DT(1,6,0)rec[-89]_rec[-211];DT(12.5,7.5,0)rec[-87]_rec[-229];DT(12.5,8.5,0)rec[-86]_rec[-227];DT(11.5,4.5,0)rec[-84]_rec[-231];DT(11.5,3.5,0)rec[-81]_rec[-233];DT(7.5,2.5,0)rec[-80]_rec[-235];DT(7.5,1.5,0)rec[-78]_rec[-237];DT(4.5,1.5,0)rec[-76]_rec[-238];DT(2,5,0)rec[-73]_rec[-213];DT(9,13,0)rec[-71]_rec[-223];DT(2,9,0)rec[-68]_rec[-216];DT(2,10,0)rec[-66]_rec[-217];DT(5,12,0)rec[-64]_rec[-221];DT(8,13,0)rec[-56]_rec[-222];DT(5,13,0)rec[-55]_rec[-218];DT(3.5,1.5,0)rec[-51]_rec[-241];DT(10.5,8.5,0)rec[-49]_rec[-107]_rec[-170]_rec[-204];DT(6.5,3.5,0)rec[-45]_rec[-114]_rec[-167]_rec[-203];DT(7.5,3.5,0)rec[-44]_rec[-82]_rec[-166]_rec[-202];DT(5.5,0.5,0)rec[-42]_rec[-117]_rec[-163]_rec[-200];DT(5.5,1.5,0)rec[-41]_rec[-79]_rec[-153]_rec[-201];DT(3.5,3.5,0)rec[-40]_rec[-119]_rec[-161]_rec[-195];DT(2.5,3.5,0)rec[-39]_rec[-70]_rec[-162]_rec[-194];DT(9,11,0)rec[-37]_rec[-103]_rec[-147]_rec[-209];DT(10,11,0)rec[-36]_rec[-59]_rec[-146]_rec[-207];DT(5,11,0)rec[-34]_rec[-67]_rec[-155]_rec[-187];DT(6,11,0)rec[-33]_rec[-100]_rec[-154]_rec[-188];DT(13.5,4.5,0)rec[-30]_rec[-109]_rec[-144]_rec[-198];DT(13.5,5.5,0)rec[-29]_rec[-61]_rec[-143]_rec[-199];DT(10.5,2.5,0)rec[-27]_rec[-112]_rec[-142]_rec[-206];DT(11.5,2.5,0)rec[-26]_rec[-85]_rec[-141]_rec[-208];DT(9.5,0.5,0)rec[-25]_rec[-52]_rec[-139]_rec[-181];DT(9.5,1.5,0)rec[-23]_rec[-115]_rec[-138]_rec[-182];DT(0,4,0)rec[-21]_rec[-91]_rec[-124]_rec[-196];DT(0,5,0)rec[-20]_rec[-75]_rec[-123]_rec[-197];DT(0,8,0)rec[-18]_rec[-60]_rec[-136]_rec[-177];DT(0,9,0)rec[-17]_rec[-93]_rec[-135]_rec[-176];DT(3,13,0)rec[-16]_rec[-99]_rec[-132]_rec[-193];DT(3,14,0)rec[-15]_rec[-58]_rec[-131]_rec[-192];DT(12.5,6.5,0)rec[-13]_rec[-57]_rec[-129]_rec[-172];DT(13.5,6.5,0)rec[-12]_rec[-108]_rec[-128]_rec[-173];DT(1,11,0)rec[-11]_rec[-14]_rec[-22]_rec[-24]_rec[-54]_rec[-77]_rec[-127]_rec[-134]_rec[-140]_rec[-145]_rec[-174]_rec[-180];DT(2,11,0)rec[-10]_rec[-53]_rec[-126]_rec[-179];DT(3,11,0)rec[-9]_rec[-96]_rec[-125]_rec[-178];DT(3,12,0)rec[-8]_rec[-28]_rec[-35]_rec[-38]_rec[-50]_rec[-72]_rec[-133]_rec[-137]_rec[-156]_rec[-165]_rec[-171]_rec[-191];DT(2,7,0)rec[-7]_rec[-90]_rec[-159]_rec[-190];DT(3,7,0)rec[-6]_rec[-65]_rec[-157]_rec[-189];DT(8,11,0)rec[-5]_rec[-32]_rec[-46]_rec[-47]_rec[-74]_rec[-88]_rec[-148]_rec[-151]_rec[-152]_rec[-160]_rec[-183]_rec[-186];DT(7,13,0)rec[-4]_rec[-63]_rec[-150]_rec[-185];DT(7,14,0)rec[-3]_rec[-101]_rec[-149]_rec[-184];DT(0,6,0)rec[-2]_rec[-19]_rec[-31]_rec[-43]_rec[-69]_rec[-83]_rec[-122]_rec[-130]_rec[-158]_rec[-164]_rec[-169]_rec[-175];DT(1,5,0)rec[-1]_rec[-212]}{The circuit is available in Crumble.} 

\begin{figure}[t]
  \centering
  \includegraphics[width=0.45\textwidth]{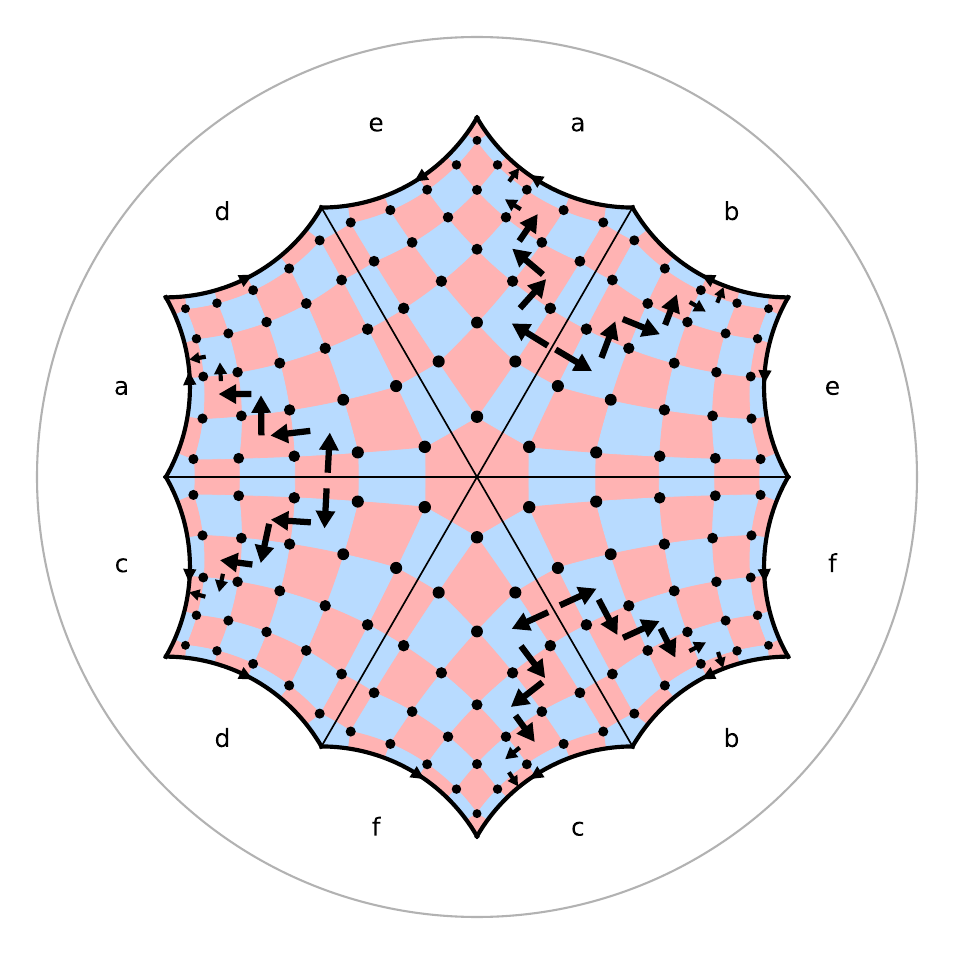}
  \caption{\{4,6\} surface. The arrows on the tiles represent the drift direction of each tile in the hex-grid circuit, in which the drift direction is flipped at the seams.}
  \label{fig:disc_genus2}
\end{figure}

Unlike the \{4,8\} surface, the \{4,6\} surface is not tile-traversable, so we cannot use the same schedule at the seams as before. Nevertheless, we also constructed a scheme for the \{4,6\} surface. It requires a seam that flips left and right or front and back to preserve the orientation after walking through multiple modules. Fortunately, we were able to find a way to flip the drift directions of the tiles at a seam by using both Bell pairs and Bell measurements. There are two types of circuits; one realizes inward tile-drift flipping, and the other realizes outward tile-drift flipping. \href{https://algassert.com/crumble#circuit=Q(3,3)0;Q(3.5,1.5)1;Q(3.5,2.5)2;Q(3.5,3.5)3;Q(3.5,4.5)4;Q(3.5,5.5)5;Q(4,2)6;Q(4,3)7;Q(4,4)8;Q(4,5)9;Q(4,6)10;Q(4.5,1.5)11;Q(4.5,2.5)12;Q(4.5,3.5)13;Q(4.5,4.5)14;Q(4.5,5.5)15;Q(5,2)16;Q(5,3)17;Q(5,4)18;Q(5,5)19;Q(6,2)20;Q(6,3)21;Q(6,4)22;Q(6,5)23;Q(6.5,1.5)24;Q(6.5,2.5)25;Q(6.5,3.5)26;Q(6.5,4.5)27;Q(6.5,5.5)28;Q(7,2)29;Q(7,3)30;Q(7,4)31;Q(7,5)32;Q(7.5,1.5)33;Q(7.5,2.5)34;Q(7.5,3.5)35;Q(7.5,4.5)36;Q(7.5,5.5)37;Q(8,3)38;Q(8,4)39;Q(8,5)40;Q(8.5,3.5)41;POLYGON(0,0,1,0.25)2_12_13_3;POLYGON(0,0,1,0.25)4_14_15_5;POLYGON(0,0,1,0.25)11_24_25_12;POLYGON(0,0,1,0.25)13_26_27_14;POLYGON(0,0,1,0.25)25_34_35_26;POLYGON(0,0,1,0.25)27_36_37_28;POLYGON(1,0,0,0.25)1_11_12_2;POLYGON(1,0,0,0.25)3_13_14_4;POLYGON(1,0,0,0.25)12_25_26_13;POLYGON(1,0,0,0.25)14_27_28_15;POLYGON(1,0,0,0.25)24_33_34_25;POLYGON(1,0,0,0.25)26_35_36_27;TICK;R_6_7_8_9_16_17_18_19_20_21_22_23_29_30_31_32;TICK;MARKZ(0)18_21_17;MARKZ(1)22_31_8;TICK;H_7_9_32_30_16_18_21_17_19_23;TICK;CX_18_22_16_20;TICK;CX_30_25_26_31_32_27_13_8_9_14_7_12_11_6_24_29_39_35_36_40;TICK;CX_27_31_22_26_25_29_30_34_35_38_32_36_20_24_18_13_12_6_7_2_3_0_14_8_9_4_16_11_39_41;TICK;CX_21_25_29_33_26_30_31_35_23_27_36_39_17_12_13_7_8_3_19_14_15_9_6_1;TICK;CX_25_30_31_26_27_32_29_24_38_34_35_39_8_13_14_9_12_7_6_11_10_15;TICK;CX_17_21_19_23;TICK;H_17_22_6_8_19_31_29_18;TICK;M_6_16_20_29_7_17_21_30_8_18_22_31_9_19_23_32;TICK;MARKZ(0)18_22_17;MARKZ(1)23;TICK;R_6_16_20_29_7_17_21_30_8_18_22_31_9_19_23_32;TICK;MARKZ(0)17_18_22;MARKZ(1)23;TICK;H_31_22_29_20_19_8_17_6_18_16;TICK;CX_17_21_19_23;TICK;CX_31_26_25_30_29_24_27_32_35_39_38_34_40_36_6_11_12_7_8_13_14_9_10_15;TICK;CX_31_35_26_30_21_25_29_33_36_39_28_32_23_27_17_12_13_7_8_3_15_9_19_14_6_1;TICK;CX_27_31_32_36_22_26_30_34_35_38_25_29_20_24_16_11_12_6_7_2_18_13_14_8_9_4;TICK;CX_32_27_26_31_30_25_24_29_34_38_39_35_36_40_13_8_7_12_11_6_9_14_15_10;TICK;CX_18_22_16_20;TICK;H_21_18_23_30_32_16_7_9_17_19;TICK;M_6_16_20_29_7_17_21_30_8_18_22_31_9_19_23_32;TICK;MARKZ(0)17_21_18;MARKZ(1)8_22_31}{The inward-flip Crumble circuit is available here.} In this circuit, the Z tiles drift inward at the seam. \href{https://algassert.com/crumble#circuit=Q(3.5,1.5)0;Q(3.5,2.5)1;Q(3.5,3.5)2;Q(3.5,4.5)3;Q(3.5,5.5)4;Q(4,2)5;Q(4,3)6;Q(4,4)7;Q(4,5)8;Q(4.5,1.5)9;Q(4.5,2.5)10;Q(4.5,3.5)11;Q(4.5,4.5)12;Q(4.5,5.5)13;Q(5,2)14;Q(5,3)15;Q(5,4)16;Q(5,5)17;Q(6,2)18;Q(6,3)19;Q(6,4)20;Q(6,5)21;Q(6.5,1.5)22;Q(6.5,2.5)23;Q(6.5,3.5)24;Q(6.5,4.5)25;Q(6.5,5.5)26;Q(7,2)27;Q(7,3)28;Q(7,4)29;Q(7,5)30;Q(7.5,1.5)31;Q(7.5,2.5)32;Q(7.5,3.5)33;Q(7.5,4.5)34;Q(7.5,5.5)35;Q(8,3)36;Q(8,4)37;Q(8,5)38;POLYGON(0,0,1,0.25)1_10_11_2;POLYGON(0,0,1,0.25)3_12_13_4;POLYGON(0,0,1,0.25)9_22_23_10;POLYGON(0,0,1,0.25)11_24_25_12;POLYGON(0,0,1,0.25)23_32_33_24;POLYGON(0,0,1,0.25)25_34_35_26;POLYGON(1,0,0,0.25)0_9_10_1;POLYGON(1,0,0,0.25)2_11_12_3;POLYGON(1,0,0,0.25)10_23_24_11;POLYGON(1,0,0,0.25)12_25_26_13;POLYGON(1,0,0,0.25)22_31_32_23;POLYGON(1,0,0,0.25)24_33_34_25;TICK;R_5_6_7_8_14_15_16_17_18_19_20_21_27_28_29_30;TICK;MARKZ(0)16;MARKZ(6)6;MARKZ(7)28;MARKZ(8)19;MARKZ(9)15;TICK;H_6_8_30_28_14_16;MARKZ(1)18;TICK;CX_16_20_14_18;TICK;CX_6_1_0_5_10_15_14_9_2_7_8_3_12_17_16_11_20_24_23_19_18_22_25_21_33_29_28_32_31_27;TICK;CX_3_7_8_12_6_10_11_15_1_5_24_19_28_23_32_27_37_33_34_29_30_25_13_17_26_21;TICK;CX_2_6_7_11_10_14_5_9_12_16_25_20_29_24_33_28_36_32_27_22_38_34_35_30_23_18;TICK;CX_1_6_11_16_7_2_17_12_3_8_5_0_15_10_9_14_19_23_24_20_32_28_27_31_29_33_34_30_22_18;TICK;CX_15_19_17_21;TICK;H_15_5_7_29_27_17;TICK;M_5_14_18_27_6_15_19_28_7_16_20_29_8_17_21_30;TICK;MARKZ(0)15;MARKZ(1)18_14_19;MARKZ(6)5;MARKZ(7)27;MARKZ(8)28;MARKZ(9)6;TICK;R_5_14_18_27_6_15_19_28_7_16_20_29_8_17_21_30;TICK;MARKZ(0)15;MARKZ(1)14_18_19;MARKZ(6)5;MARKZ(7)27;MARKZ(8)28;MARKZ(9)6;TICK;H_29_27_17_7_15_5;TICK;CX_15_19_17_21;TICK;CX_5_0_15_10_1_6_11_16_7_2_3_8_17_12_19_23_24_20_21_25_22_18_9_14_27_31_32_28_29_33_34_30;TICK;CX_7_11_12_16_4_8_13_17_2_6_10_14_5_9_23_18_27_22_29_24_33_28_36_32_25_20_35_30_38_34;TICK;CX_6_10_1_5_11_15_3_7_8_12_13_17_24_19_28_23_32_27_30_25_34_29_37_33_26_21;TICK;CX_2_7_12_17_8_3_16_11_6_1_0_5_10_15_14_9_18_22_23_19_20_24_25_21_31_27_28_32_33_29_30_34;TICK;CX_16_20_14_18;TICK;H_16_28_30_14_6_8;TICK;M_5_14_18_27_6_15_19_28_7_16_20_29_8_17_21_30;DT(5,4,0)rec[-7]_rec[-10];DT(7,4,0)rec[-5]_rec[-6];TICK;MARKZ(0)16;MARKZ(1)18;MARKZ(6)6;MARKZ(7)28;MARKZ(8)19;MARKZ(9)15}{The outward-flip Crumble circuit is available here.} In this circuit, the Z tiles drift outward at the seam. Moreover, we can measure the hexagonal stabilizers. \href{https://algassert.com/crumble#circuit=Q(1,5)0;Q(1,6)1;Q(1,7)2;Q(1.5,4.5)3;Q(1.5,5.5)4;Q(1.5,6.5)5;Q(2,4)6;Q(2,5)7;Q(2,6)8;Q(2,7)9;Q(2.5,4.5)10;Q(2.5,5.5)11;Q(2.5,6.5)12;Q(3,4)13;Q(3,5)14;Q(3,6)15;Q(3,7)16;Q(3.5,1.5)17;Q(3.5,2.5)18;Q(3.5,3.5)19;Q(3.5,4.5)20;Q(3.5,5.5)21;Q(3.5,6.5)22;Q(4,1)23;Q(4,2)24;Q(4,3)25;Q(4,4)26;Q(4,5)27;Q(4,6)28;Q(4,7)29;Q(4,8)30;Q(4,9)31;Q(4,10)32;Q(4.5,0.5)33;Q(4.5,1.5)34;Q(4.5,2.5)35;Q(4.5,3.5)36;Q(4.5,8.5)37;Q(4.5,9.5)38;Q(4.5,10.5)39;Q(5,1)40;Q(5,2)41;Q(5,3)42;Q(5,8)43;Q(5,9)44;Q(5,10)45;Q(5,11)46;Q(5.5,0.5)47;Q(5.5,1.5)48;Q(5.5,2.5)49;Q(5.5,3.5)50;Q(5.5,8.5)51;Q(5.5,9.5)52;Q(5.5,10.5)53;Q(6,1)54;Q(6,2)55;Q(6,3)56;Q(6,8)57;Q(6,9)58;Q(6,10)59;Q(6,11)60;Q(6.5,0.5)61;Q(6.5,1.5)62;Q(6.5,2.5)63;Q(6.5,3.5)64;Q(6.5,8.5)65;Q(6.5,9.5)66;Q(6.5,10.5)67;Q(7,8)68;Q(7,9)69;Q(7,10)70;Q(7,11)71;Q(7.5,1.5)72;Q(7.5,2.5)73;Q(7.5,3.5)74;Q(8,1)75;Q(8,2)76;Q(8,3)77;Q(8.5,0.5)78;Q(8.5,1.5)79;Q(8.5,2.5)80;Q(8.5,3.5)81;Q(9,1)82;Q(9,2)83;Q(9,3)84;Q(9,8)85;Q(9,9)86;Q(9,10)87;Q(9,11)88;Q(9.5,0.5)89;Q(9.5,1.5)90;Q(9.5,2.5)91;Q(9.5,3.5)92;Q(9.5,8.5)93;Q(9.5,9.5)94;Q(9.5,10.5)95;Q(10,1)96;Q(10,2)97;Q(10,3)98;Q(10,4)99;Q(10,5)100;Q(10,6)101;Q(10,7)102;Q(10,8)103;Q(10,9)104;Q(10,10)105;Q(10,11)106;Q(10.5,0.5)107;Q(10.5,1.5)108;Q(10.5,2.5)109;Q(10.5,3.5)110;Q(10.5,4.5)111;Q(10.5,5.5)112;Q(10.5,6.5)113;Q(10.5,8.5)114;Q(10.5,9.5)115;Q(10.5,10.5)116;Q(11,4)117;Q(11,5)118;Q(11,6)119;Q(11,7)120;Q(11,8)121;Q(11,9)122;Q(11,10)123;Q(11,11)124;Q(11.5,4.5)125;Q(11.5,5.5)126;Q(11.5,6.5)127;Q(11.5,8.5)128;Q(11.5,9.5)129;Q(11.5,10.5)130;Q(12,4)131;Q(12,5)132;Q(12,6)133;Q(12,7)134;Q(12,8)135;Q(12,9)136;Q(12,10)137;Q(12.5,4.5)138;Q(12.5,5.5)139;Q(12.5,6.5)140;Q(13,5)141;Q(13,6)142;Q(13,7)143;POLYGON(0,0,1,0.25)82_96_97_83;POLYGON(0,0,1,0.25)76_83_84_77;POLYGON(0,0,1,0.25)111_125_126_112;POLYGON(0,0,1,0.25)126_139_140_127;POLYGON(0,0,1,0.25)10_20_21_11;POLYGON(0,0,1,0.25)4_11_12_5;POLYGON(0,0,1,0.25)37_51_52_38;POLYGON(0,0,1,0.25)52_66_67_53;POLYGON(0,0,1,0.25)40_54_55_41;POLYGON(0,0,1,0.25)24_41_42_25;POLYGON(0,0,1,0.25)114_128_129_115;POLYGON(0,0,1,0.25)94_115_116_95;POLYGON(1,0,0,0.25)75_82_83_76;POLYGON(1,0,0,0.25)83_97_98_84;POLYGON(1,0,0,0.25)125_138_139_126;POLYGON(1,0,0,0.25)112_126_127_113;POLYGON(1,0,0,0.25)3_10_11_4;POLYGON(1,0,0,0.25)11_21_22_12;POLYGON(1,0,0,0.25)51_65_66_52;POLYGON(1,0,0,0.25)38_52_53_39;POLYGON(1,0,0,0.25)23_40_41_24;POLYGON(1,0,0,0.25)41_55_56_42;POLYGON(1,0,0,0.25)93_114_115_94;POLYGON(1,0,0,0.25)115_129_130_116;TICK;TICK;R_100_117_118_120_132_134_119_133_142_73_109_72_108_78_79_80_81_89_90_91_17_47_48_50_34_36_35_49_63_0_27_1_28_6_7_8_13_14_15_16_43_46_57_60_31_44_58_69_32_45_59_70_86_136_87_137_103_104_105_106_121_122_123_124_131_101_62_92_64_110_68_9_85_29_141_143_74_18_33_61_2_30_135_102_26_19_71_88_107_99;MARKZ(0)85_110_29;MARKZ(1)32_141_33;MARKZ(2)74_62_134_135_43_2;MARKZ(3)88_26_107;TICK;H_133_118_90_80_14_8_44_59_101_48_35_81_110_50_9_29_105_122_69_121_85_73_142_143_141_89_33_47_1_61_13_32_31_136_30_106_19_71_99_120_92_63_16_57_103;TICK;CX_101_109_81_62_110_64_50_28_9_43_29_68_69_86_121_134_85_102_141_72_143_74_89_18_33_0_61_2_13_60_32_137_30_135_106_117_19_26_71_88_99_107;TICK;CX_126_119_138_132_118_125_133_139_101_112_109_97_96_108_90_82_75_79_83_91_92_84_80_76_77_81_48_40_23_34_41_49_50_42_35_24_25_36_63_55_54_62_56_64_98_110_11_15_3_7_28_21_14_10_20_27_16_12_8_4_5_9_22_29_44_38_59_53_52_58_39_45_69_66_57_51_37_43_67_70_65_68_122_129_115_104_130_123_105_116_95_87_86_94_103_114_128_121_93_85_120_127_140_134_113_102_111_100;TICK;CX_118_111_133_126_127_119_125_117_139_132_141_138_120_113_112_100_84_91_97_108_90_96_80_83_76_79_72_75_82_89_92_98_48_41_55_49_63_56_42_36_35_25_24_18_40_34_33_23_12_15_8_11_4_7_0_3_10_13_14_20_21_27_16_22_44_52_59_67_66_70_51_58_57_65_38_45_32_39_53_60_114_104_122_115_129_123_137_130_116_106_105_95_94_87_103_93_74_77_143_140_2_5_61_54_30_37_135_128;TICK;CX_132_125_126_118_119_112_113_101_134_127_140_133_142_139_138_131_77_80_81_84_73_76_79_82_75_78_83_90_91_97_98_109_34_24_23_17_41_35_49_42_56_50_54_48_62_55_47_40_11_14_7_10_3_6_1_4_5_8_9_12_15_21_22_28_52_59_58_66_65_69_43_51_37_44_45_53_39_46_31_38_123_116_115_105_104_94_93_86_121_114_128_122_136_129_130_124_20_26_25_19_67_71_95_88_111_99_96_107;TICK;CX_132_138_119_126_139_133_127_120_125_118_112_101_100_111_134_140_97_109_108_96_91_83_79_75_82_90_76_80_84_92_81_77_34_23_24_35_42_50_36_25_49_41_40_48_55_63_62_54_64_56_110_98_10_14_21_28_27_20_15_11_7_3_4_8_12_16_9_5_29_22_38_44_51_57_58_52_45_39_53_59_66_69_70_67_43_37_68_65_123_130_104_115_129_122_114_103_121_128_116_105_94_86_87_95_85_93_102_113;TICK;CX_100_108_92_63_36_27_64_29_16_57_70_87_68_85_103_120_142_73_78_17_47_1_6_46_31_136_124_131_102_110_107_19_26_71_88_99;TICK;H_132_119_100_79_91_81_34_49_92_62_36_15_7_16_43_9_70_123_104_58_45_103_121_134_102_68_64_143_142_74_78_47_61_2_6_31_30_135_124_137_141_32_0_33_72_26_107_88;TICK;M_100_141_117_118_120_132_134_119_133_142_73_109_72_108_78_79_80_81_89_90_91_92_17_62_47_48_50_33_34_36_18_35_49_63_0_27_1_28_6_7_8_9_13_14_15_16_43_46_57_60_31_44_58_69_32_45_59_70_86_136_137_103_104_105_106_121_122_123_124_131_101_110_64_29_85_102_68_87_143_74_61_2_30_135_19_99_107_88_71_26;MARKZ(0)102_68_64;MARKZ(1)33_78_141_137_124_32_0_6_72;MARKZ(3)108_99_87_71_27_19;TICK;R_100_141_117_118_120_132_134_119_133_142_73_109_72_108_78_79_80_81_89_90_91_92_17_62_47_48_50_33_34_36_18_35_49_63_0_27_1_28_6_7_8_9_13_14_15_16_43_46_57_60_31_44_58_69_32_45_59_70_86_136_137_103_104_105_106_121_122_123_124_131_101_64_29_87_85_102_68_110_143_74_61_2_30_135_107_99_71_88_26_19;MARKZ(0)102_68_64;MARKZ(1)33_78_141_137_124_32_0_6_72;MARKZ(3)108_99_87_71_27_19;TICK;H_132_119_100_91_79_34_49_81_92_62_36_16_9_43_70_134_121_103_102_68_64_143_74_72_142_78_61_47_2_58_45_104_123_7_15_6_31_30_135_124_137_141_33_0_32_107_26_88;TICK;CX_100_108_92_63_36_27_64_29_16_57_70_87_68_85_103_120_142_73_78_17_47_1_6_46_31_136_124_131_102_110_107_19_26_71_88_99;TICK;CX_139_133_127_120_119_126_132_138_125_118_112_101_100_111_134_140_76_80_84_92_91_83_79_75_82_90_97_109_108_96_81_77_40_48_55_63_62_54_34_23_49_41_64_56_24_35_42_50_36_25_110_98_10_14_21_28_15_11_7_3_4_8_12_16_9_5_27_20_29_22_58_52_45_39_53_59_66_69_68_65_51_57_38_44_43_37_70_67_116_105_104_115_123_130_129_122_114_103_121_128_94_86_87_95_85_93_102_113;TICK;CX_140_133_126_118_142_139_132_125_138_131_134_127_119_112_113_101_77_80_73_76_81_84_91_97_83_90_79_82_75_78_98_109_54_48_47_40_23_17_34_24_41_35_49_42_56_50_62_55_11_14_7_10_3_6_15_21_22_28_9_12_5_8_1_4_58_66_65_69_52_59_45_53_39_46_37_44_31_38_43_51_115_105_104_94_93_86_121_114_128_122_136_129_123_116_130_124_111_99_96_107_95_88_67_71_20_26_25_19;TICK;CX_139_132_141_138_133_126_127_119_120_113_112_100_118_111_125_117_84_91_80_83_76_79_72_75_82_89_90_96_97_108_92_98_48_41_55_49_63_56_42_36_35_25_24_18_33_23_40_34_12_15_16_22_8_11_4_7_0_3_10_13_14_20_21_27_59_67_53_60_66_70_57_65_51_58_44_52_38_45_32_39_105_95_94_87_114_104_103_93_122_115_129_123_116_106_137_130_143_140_74_77_2_5_61_54_135_128_30_37;TICK;CX_138_132_126_119_133_139_120_127_140_134_101_112_118_125_111_100_90_82_75_79_83_91_92_84_80_76_77_81_109_97_96_108_41_49_56_64_23_34_63_55_48_40_54_62_50_42_35_24_25_36_98_110_11_15_14_10_28_21_3_7_8_4_16_12_5_9_20_27_59_53_69_66_67_70_39_45_52_58_65_68_57_51_44_38_37_43_22_29_115_104_130_123_105_116_95_87_86_94_122_129_103_114_128_121_93_85_113_102;TICK;CX_101_109_81_62_110_64_50_28_29_68_9_43_69_86_121_134_85_102_143_74_141_72_89_18_61_2_33_0_13_60_32_137_30_135_106_117_71_88_99_107_19_26;TICK;H_133_118_101_80_90_81_50_9_8_14_69_121_122_105_59_44_85_29_110_142_143_73_35_48_89_47_61_1_13_32_30_31_136_106_33_141_120_92_63_16_57_103;TICK;M_100_141_117_118_120_132_134_119_133_142_73_109_72_108_78_79_80_81_89_90_91_92_17_62_47_48_50_33_34_18_35_49_63_0_27_1_6_7_8_9_13_14_15_16_43_46_57_60_31_44_58_69_32_45_59_70_86_87_137_103_104_105_106_121_122_123_124_131_101_29_68_85_102_110_143_61_2_30_74_88_107_26_99_36_19_64_28_136_135;MARKZ(0)85_110_29;MARKZ(1)141_33_32;MARKZ(2)74_62_134_135_43_2;MARKZ(3)107_88_26;DT(11,5,0)rec[-89]_rec[-176];DT(11,6,0)rec[-85]_rec[-172];DT(12,6,0)rec[-82]_rec[-171];DT(12,5,0)rec[-81]_rec[-174];DT(10.5,3.5,0)rec[-78]_rec[-108]_rec[-109]_rec[-168];DT(9.5,1.5,0)rec[-76]_rec[-160];DT(7.5,2.5,0)rec[-74]_rec[-77]_rec[-84]_rec[-169];DT(8.5,1.5,0)rec[-73]_rec[-164];DT(6.5,1.5,0)rec[-72]_rec[-156]_rec[-158]_rec[-162];DT(8.5,2.5,0)rec[-69]_rec[-163];DT(9.5,2.5,0)rec[-68]_rec[-159];DT(4.5,1.5,0)rec[-64]_rec[-151];DT(4.5,3.5,0)rec[-63]_rec[-150];DT(3.5,2.5,0)rec[-60]_rec[-67]_rec[-75]_rec[-149]_rec[-157]_rec[-161];DT(10.5,0.5,0)rec[-59]_rec[-70]_rec[-71]_rec[-93];DT(5.5,1.5,0)rec[-58]_rec[-154];DT(5.5,2.5,0)rec[-57]_rec[-147];DT(3,5,0)rec[-55]_rec[-136];DT(1,6,0)rec[-52]_rec[-56]_rec[-61]_rec[-143];DT(2,5,0)rec[-51]_rec[-140];DT(5,8,0)rec[-50]_rec[-133]_rec[-134]_rec[-138];DT(2,6,0)rec[-47]_rec[-139];DT(3,6,0)rec[-46]_rec[-135];DT(6,9,0)rec[-43]_rec[-127];DT(6,11,0)rec[-42]_rec[-44]_rec[-53]_rec[-130]_rec[-132]_rec[-137];DT(5,10,0)rec[-40]_rec[-124];DT(5,9,0)rec[-39]_rec[-128];DT(7,10,0)rec[-38]_rec[-122];DT(11,11,0)rec[-37]_rec[-62]_rec[-88]_rec[-111]_rec[-119]_rec[-125]_rec[-141]_rec[-145]_rec[-152]_rec[-165]_rec[-167]_rec[-178];DT(4,4,0)rec[-35]_rec[-48]_rec[-49]_rec[-90];DT(6,10,0)rec[-34]_rec[-123];DT(9,8,0)rec[-33]_rec[-105]_rec[-121]_rec[-126];DT(10,10,0)rec[-32]_rec[-116];DT(10,9,0)rec[-30]_rec[-117];DT(11,9,0)rec[-29]_rec[-113];DT(9,11,0)rec[-27]_rec[-28]_rec[-86]_rec[-92];DT(11,8,0)rec[-26]_rec[-114]_rec[-118]_rec[-173];DT(11,10,0)rec[-25]_rec[-112];DT(12,9,0)rec[-24]_rec[-31]_rec[-36]_rec[-120];DT(12,4,0)rec[-22]_rec[-23]_rec[-87]_rec[-110]_rec[-115]_rec[-177];DT(10,5,0)rec[-21]_rec[-179];DT(6,8,0)rec[-19]_rec[-131];DT(11,7,0)rec[-17]_rec[-175];DT(7,8,0)rec[-16]_rec[-18]_rec[-20]_rec[-103]_rec[-104]_rec[-107];DT(7.5,3.5,0)rec[-15]_rec[-79]_rec[-80]_rec[-100]_rec[-101]_rec[-170];DT(1,7,0)rec[-14]_rec[-54]_rec[-65]_rec[-98]_rec[-99]_rec[-155];DT(7,11,0)rec[-8]_rec[-9]_rec[-10]_rec[-91]_rec[-94]_rec[-95]_rec[-102]_rec[-144]_rec[-166];DT(4.5,2.5,0)rec[-6]_rec[-148];DT(6.5,2.5,0)rec[-4]_rec[-146];DT(4,7,0)rec[-3]_rec[-106]_rec[-142]_rec[-153];DT(12,8,0)rec[-2]_rec[-12]_rec[-41]_rec[-96]_rec[-97]_rec[-129];DT(12,7,0)rec[-1]_rec[-11]_rec[-13]_rec[-45]_rec[-66]_rec[-83]}{The circuit is available in Crumble.} An example of the \{4,6\} surface is shown in Fig.~\ref{fig:disc_genus2}.

From these observations, we anticipate that we can implement the hex-grid technique with the full fault distance for a broad class of hyperbolic surface codes. Theoretically showing this property is left for future work.

\begin{figure*}[t]
  \centering
  \includegraphics[width=0.80\textwidth]{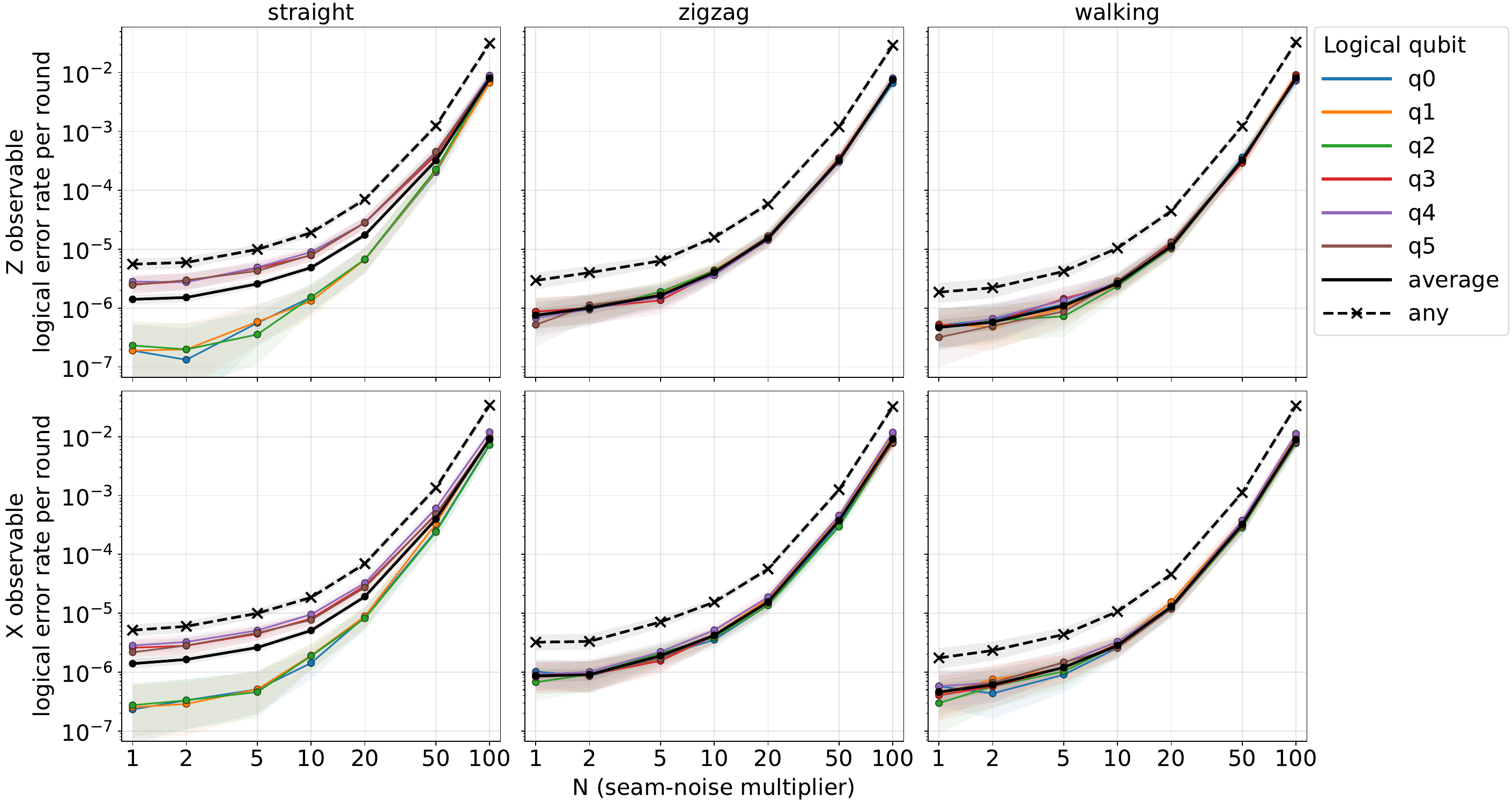}
  \caption{Logical error rates of the \{4,8\} surface with three schedules: \texttt{straight}, \texttt{zigzag}, and \texttt{walking}.}
  \label{fig:lers_lrc_genus3}
\end{figure*}

\subsection{Numerical Evaluation}
We tested the performance of boundary-connected surface codes with module size $L=5$ under the SI1000 noise model, with bulk error rate $p_\text{bulk}$ and seam error rate $p_\text{seam}=Np_\text{bulk}$, where $N$ is a noise multiplier. The circuits were decoded with the two-pass decoder in PyMatching~\cite{fowler2013optimal,higgott2022pymatching}.
In this simulation, we also verified that all the methods preserve the full fault distance using the shortest graphlike error search in Stim. However, we could not test them with the heuristic search that includes hyperedges. This is because the circuits contain many qubits even when the module size is $L=3$, and the heuristic search takes a prohibitively long time. 

We implemented three schedules: \texttt{straight}, \texttt{zigzag}, and \texttt{walking} circuits with long-range couplers on the \{4,8\} surface. These three names represent the CNOT schedules. In the \texttt{straight} circuit, each tile drifts in the same direction in every round, whereas in the \texttt{zigzag} circuit, each tile alternates the drift direction between north and east, as $\uparrow\ \rightarrow\ \uparrow\ \rightarrow \cdots$. The \texttt{walking} circuit is the hex-grid walking circuit that swaps the data qubits and measure qubits in every round so that it refreshes physical qubits by reset and removes leakage errors~\cite{mcewen2023relaxing,eickbusch2026resolving}. Both circuits were proposed in Ref.\cite{low2026denser}.

The results are shown in Fig.~\ref{fig:lers_lrc_genus3}. For the \texttt{straight} circuit, the logical error rates fall into two groups. This asymmetry may come from the fact that there are two types of logical operators: those parallel to the shortened hook-error edges and those perpendicular to them. Thus, the parallel ones may have lower logical error rates, and the perpendicular ones higher rates. A similar behavior is also observed in the single-module hex-grid implementation~\cite{hirai2026no}. This asymmetry can be eliminated in the \texttt{zigzag} circuit shown in the middle panel because changing the tile-drift direction corresponds to changing the shortened hook-error edges. Thus, the logical error rates are balanced in both directions, which effectively improves them. In addition, the \texttt{walking} circuit improves them further. This also does not introduce asymmetry in the logical error rates. This is because the circuit makes the shortened hook-error edges diagonal in the space direction so that all logical operators are equally affected by the hook-error edges.

\begin{figure}[t]
  \centering
  \includegraphics[width=0.48\textwidth]{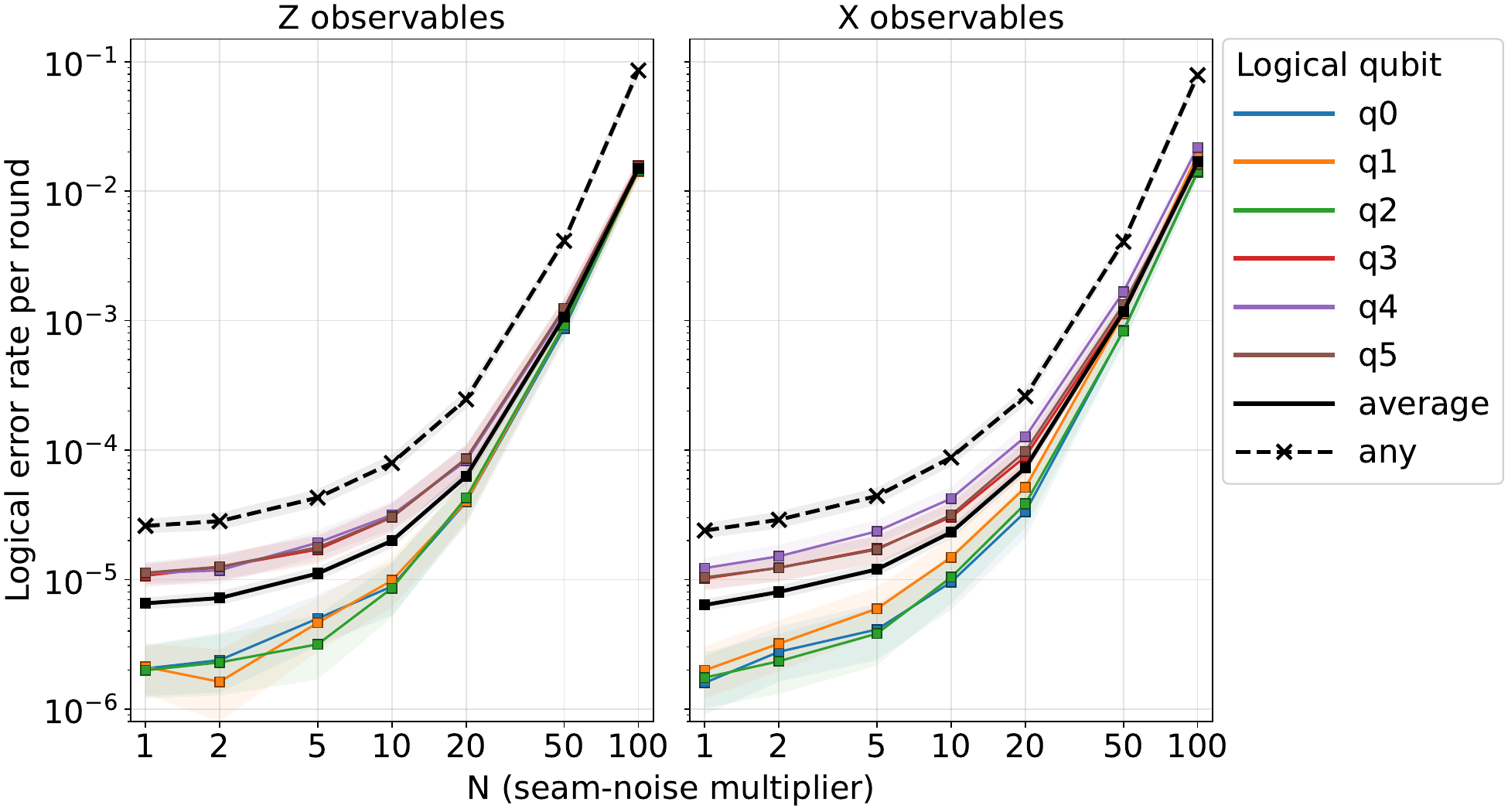}
  \caption{Logical error rates of the \{4,8\} surface with the seams using both Bell pairs and Bell measurements.}
  \label{fig:lers_bell_genus3}
\end{figure}

We then replaced all the long-range couplers with Bell pairs and Bell measurements. The results are shown in Fig.~\ref{fig:lers_bell_genus3}. As in the case of inter-module lattice surgery, this replacement increases the logical error rates compared with the long-range coupler variants because of the additional ancilla qubits at the seam. This circuit also exhibits an asymmetry similar to the one observed before. We expect that a zigzag circuit may help mitigate this asymmetry. We leave its implementation and evaluation for future work.

\begin{figure}[t]
  \centering
  \includegraphics[width=0.48\textwidth]{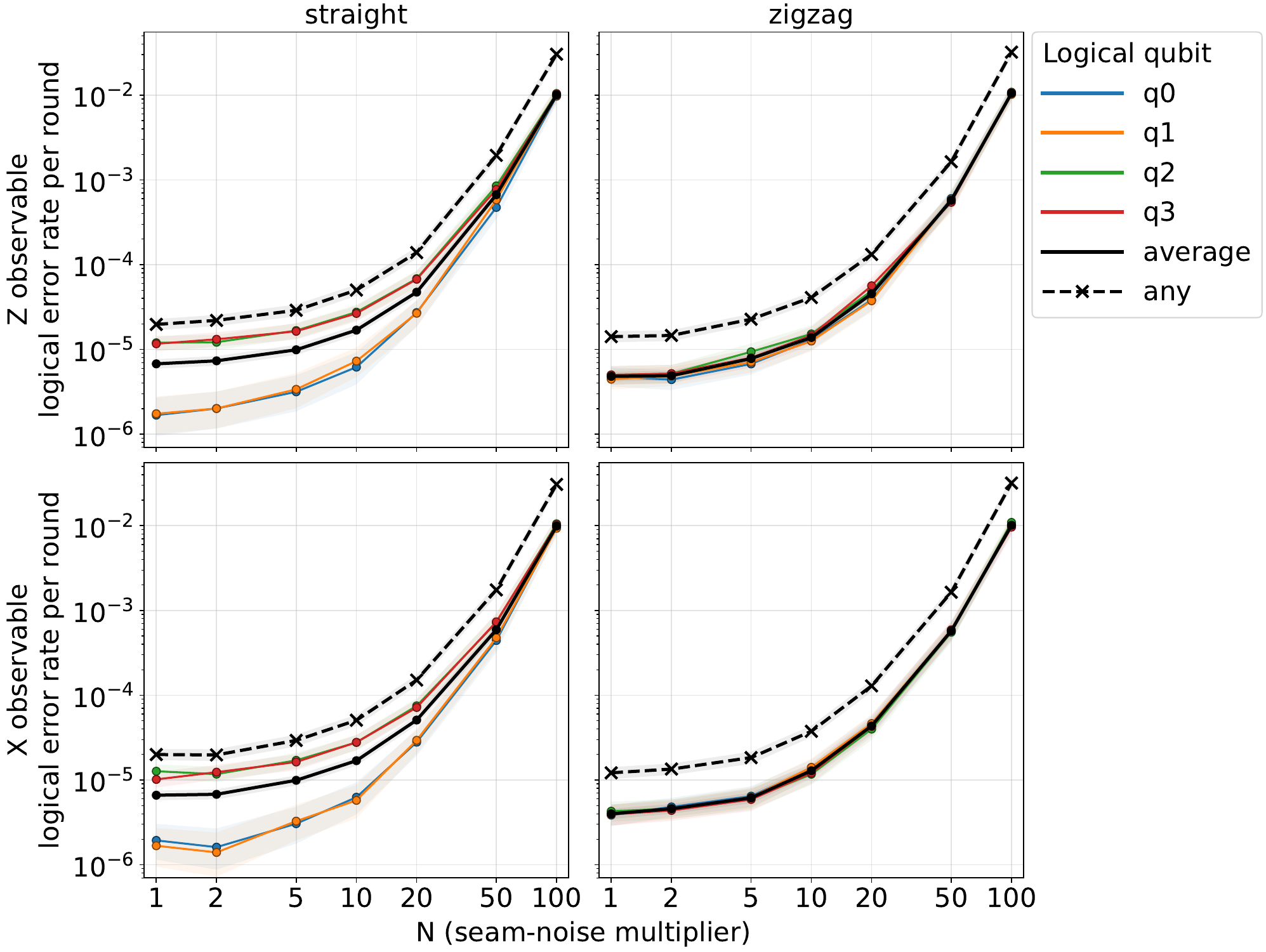}
  \caption{Logical error rates of the \{4,6\} surface with the inward and outward circuits at the seams. In the left panel, the tiles drift in a straight line, and in the right panel, they drift in a zigzag.}
  \label{fig:lers_bell_genus2}
\end{figure}

Finally, we tested the \{4,6\} surface, which requires hexagonal stabilizers that break tile traversability. The results are shown in Fig.~\ref{fig:lers_bell_genus2}. In the left panel, the tiles drift in a straight line, and in the right panel, they drift in a zigzag. As in the case of the \{4,8\} surface, the logical error rates fall into two groups, and the reason may be the same as before. Also, the zigzag circuit eliminates this asymmetry and effectively improves the logical error rates. We believe that there is a walking-circuit implementation for non-traversable tilings, but we leave this for future work.

\section{Discussion}
\label{sec:discussion}

In this work, we proposed several types of inter-module interfaces, based on long-range couplers, Bell pairs, or Bell measurements. All of them require only $d$ noisy links per round and preserve the full distance. We then applied the inter-module TELS technique to reduce the number of rounds required for inter-module lattice surgery. Thus, we achieved efficient inter-module lattice surgery with $d$ noisy links and $d/2$ rounds, for a total of $d^2/2$ noisy physical communications per logical Bell-pair generation. We also applied these interfaces to boundary-connected surface codes and confirmed that they preserve the full distance in this setting. Additionally, we proposed ways to implement both \{4,8\} and \{4,6\} surfaces with our interfaces. We then tested the circuits under circuit-level noise and improved the logical error rates by using various hex-grid implementations of the surface code. The walking circuit has the lowest logical error rates.

We leave several questions for future work. First, it is unclear whether the seam circuit can be implemented with only $d$ ancilla qubits and only pre-shared Bell pairs, that is, without Bell measurements across the seam. Such an implementation would simplify the device design. Second, there is room for improving the performance of inter-module TELS. In this work, we used only classical iceberg codes for TELS, although other codes could be used in general. Therefore, it is an important task to find a code suited to inter-module communication. We think that the key is how to reduce the size of the metacheck detectors, because large detectors have high weight and are susceptible to errors. Third, it is essential to explore applying inter-module TELS to protocols other than logical Bell-pair generation circuits. We targeted logical Bell-pair generation circuits because all hyperedges in the decoding graph can be decomposed into edges, and the whole graph, including the TELS codes, can be decoded all at once by a matching decoder. Exploring whether there are logical communication circuits other than Bell-pair generation that can be decoded by a matching decoder is an important future task. Finally, Ref.~\cite{higgott2026low} has recently shown that boundary-connected color codes have much higher encoding rates than boundary-connected surface codes, so studying efficient inter-module communication in color codes is an important step as well.

\section*{Note added}
During the final preparation of this manuscript, we became aware of concurrent and independent work by Hillmann and Haug~\cite{hillmann2026distance}, who also employed hexagonal connectivity to reduce the inter-module communication cost of surface-code lattice surgery while preserving the full fault distance. Their construction closely resembles the Bell-pair-based interface shown in the left panel of Fig.~\ref{fig:interface}. The present work further explores interfaces incorporating Bell measurements, the integration of temporally encoded lattice surgery, and extensions to modular hyperbolic surface codes.

\section*{Code availability}
The source code used to construct the circuits and perform the simulations in this work is available at Ref.~\cite{github}.

\section*{Acknowledgments}
YH proposed the hex-grid communication scheme and its application to modular hyperbolic surface codes, constructed all the circuits, simulated them, and prepared the manuscript. YS provided advice on inter-module communication and device characteristics and supervised the project. We thank Shota Ikari and Yosuke Ueno for fruitful discussions on inter-module communication.

This work is supported by MEXT Q-LEAP Grant No.~JPMXS0120319794, JPMXS0118068682, JST Moonshot R\&D Grant No.~JPMJMS256E, JST CREST Grant No.~JPMJCR23I4, JPMJCR24I4, JPMJCR25I4, and MEXT Feasibility Study on the future HPCI.

\bibliography{ref}

@article{chamberland2022universal,
  title={Universal quantum computing with twist-free and temporally encoded lattice surgery},
  author={Chamberland, Christopher and Campbell, Earl T},
  journal={PRX Quantum},
  volume={3},
  number={1},
  pages={010331},
  year={2022},
  publisher={APS}
}

@article{hirai2026no,
  title={No more hooks in the surface code: Distance-preserving syndrome extraction for arbitrary layouts at minimum depth},
  author={Hirai, Yuga and Ikari, Shota and Ueno, Yosuke and Suzuki, Yasunari},
  journal={arXiv preprint arXiv:2603.01628},
  year={2026}
}

@article{mcewen2023relaxing,
  title={Relaxing hardware requirements for surface code circuits using time-dynamics},
  author={McEwen, Matt and Bacon, Dave and Gidney, Craig},
  journal={Quantum},
  volume={7},
  pages={1172},
  year={2023},
  publisher={Verein zur F{\"o}rderung des Open Access Publizierens in den Quantenwissenschaften}
}

@article{horsman2012surface,
  title={Surface code quantum computing by lattice surgery},
  author={Horsman, Dominic and Fowler, Austin G and Devitt, Simon and Meter, Rodney Van},
  journal={New Journal of Physics},
  volume={14},
  number={12},
  pages={123011},
  year={2012},
  publisher={IOP Publishing}
}

@article{higgott2026low,
  title={Low-overhead quantum error correction with boundary-connected planar modules},
  author={Higgott, Oscar and Sayginel, Hasan and Heras, Francisco JH and He, Zhiyang and Jochym-O'Connor, Tomas and Senior, Andrew W and Zhang, Lei M and Edlich, Thomas and Spencer, James S and McEwen, Matt and others},
  journal={arXiv preprint arXiv:2610.03682},
  year={2026}
}

@article{gidney2025yoked,
  title={Yoked surface codes},
  author={Gidney, Craig and Newman, Michael and Brooks, Peter and Jones, Cody},
  journal={Nature Communications},
  volume={16},
  number={1},
  pages={4498},
  year={2025},
  publisher={Nature Publishing Group UK, London}
}

@article{higgott2022pymatching,
  title={Pymatching: A python package for decoding quantum codes with minimum-weight perfect matching},
  author={Higgott, Oscar},
  journal={ACM Transactions on Quantum Computing},
  volume={3},
  number={3},
  pages={1--16},
  year={2022},
  publisher={ACM, New York, NY}
}

@article{fowler2013optimal,
  title={Optimal complexity correction of correlated errors in the surface code},
  author={Fowler, Austin G},
  journal={arXiv preprint arXiv:1310.0863},
  year={2013}
}

@article{haug2025lattice,
  title={Lattice surgery with bell measurements: Modular fault-tolerant quantum computation at low entanglement cost},
  author={Haug, Trond Hjerpekj{\o}n and Hillmann, Timo and Kockum, Anton Frisk and Van Laer, Rapha{\"e}l},
  journal={arXiv preprint arXiv:2510.13541},
  year={2025}
}

@article{gidney2021stim,
  title={Stim: a fast stabilizer circuit simulator},
  author={Gidney, Craig},
  journal={Quantum},
  volume={5},
  pages={497},
  year={2021},
  publisher={Verein zur F{\"o}rderung des Open Access Publizierens in den Quantenwissenschaften}
}

@article{low2026denser,
  title={A Denser Planar Surface Code},
  author={Low, Guang Hao and Huggins, William J and Berry, Dominic W and Khattar, Tanuj and White, Alec F and Rubin, Nicholas C and Babbush, Ryan},
  journal={arXiv preprint arXiv:2605.30455},
  year={2026}
}

@article{eickbusch2026resolving,
  title={Resolving and Suppressing Temporally Correlated Noise in Quantum Error Correction},
  author={Eickbusch, Alec and Noll, Nick and Newman, Michael and McEwen, Matt and Martin, Leigh S and Morvan, Alexis and Roberts, Gabrielle and Ding, Chunyang and Sivak, Volodymyr and Lacroix, Nathan and others},
  journal={arXiv preprint arXiv:2611.21578},
  year={2026}
}

@article{higgott2025sparse,
  title={Sparse blossom: correcting a million errors per core second with minimum-weight matching},
  author={Higgott, Oscar and Gidney, Craig},
  journal={Quantum},
  volume={9},
  pages={1600},
  year={2025},
  publisher={Verein zur F{\"o}rderung des Open Access Publizierens in den Quantenwissenschaften}
}

@article{gidney2025factor,
  title={How to factor 2048 bit RSA integers with less than a million noisy qubits},
  author={Gidney, Craig},
  journal={arXiv preprint arXiv:2505.15917},
  year={2025}
}

@article{khattar2026quantum,
  title={Quantum attacks on elliptic curve cryptography within the block times of most cryptocurrencies},
  author={Khattar, Tanuj and Zalcman, Adam and Eker{\aa}, Martin and Babbush, Ryan and Gidney, Craig},
  journal={arXiv preprint arXiv:2612.13694},
  year={2026}
}

@article{gidney2021factor,
  title={How to factor 2048 bit RSA integers in 8 hours using 20 million noisy qubits},
  author={Gidney, Craig and Eker{\aa}, Martin},
  journal={Quantum},
  volume={5},
  pages={433},
  year={2021},
  publisher={Verein zur F{\"o}rderung des Open Access Publizierens in den Quantenwissenschaften}
}

@inproceedings{shor1994algorithms,
  title={Algorithms for quantum computation: discrete logarithms and factoring},
  author={Shor, Peter W},
  booktitle={Proceedings 35th annual symposium on foundations of computer science},
  pages={124--134},
  year={1994},
  organization={Ieee}
}

@article{shor1999polynomial,
  title={Polynomial-time algorithms for prime factorization and discrete logarithms on a quantum computer},
  author={Shor, Peter W},
  journal={SIAM review},
  volume={41},
  number={2},
  pages={303--332},
  year={1999},
  publisher={SIAM}
}

@article{babbush2026securing,
  title={Securing elliptic curve cryptocurrencies against quantum vulnerabilities: Resource estimates and mitigations},
  author={Babbush, Ryan and Zalcman, Adam and Gidney, Craig and Broughton, Michael and Khattar, Tanuj and Neven, Hartmut and Bergamaschi, Thiago and Drake, Justin and Boneh, Dan},
  journal={PRX Quantum},
  volume={7},
  number={3},
  pages={031001},
  year={2026},
  publisher={APS}
}

@article{low2025fast,
  title={Fast quantum simulation of electronic structure by spectral amplification},
  author={Low, Guang Hao and King, Robbie and Berry, Dominic W and Han, Qiushi and DePrince III, A Eugene and White, Alec F and Babbush, Ryan and Somma, Rolando D and Rubin, Nicholas C},
  journal={Physical Review X},
  volume={15},
  number={4},
  pages={041016},
  year={2025},
  publisher={APS}
}

@article{rubin2023fault,
  title={Fault-tolerant quantum simulation of materials using Bloch orbitals},
  author={Rubin, Nicholas C and Berry, Dominic W and Malone, Fionn D and White, Alec F and Khattar, Tanuj and DePrince III, A Eugene and Sicolo, Sabrina and K{\"u}ehn, Michael and Kaicher, Michael and Lee, Joonho and others},
  journal={PRX quantum},
  volume={4},
  number={4},
  pages={040303},
  year={2023},
  publisher={APS}
}

@article{krinner2022realizing,
  title={Realizing repeated quantum error correction in a distance-three surface code},
  author={Krinner, Sebastian and Lacroix, Nathan and Remm, Ants and Di Paolo, Agustin and Genois, Elie and Leroux, Catherine and Hellings, Christoph and Lazar, Stefania and Swiadek, Francois and Herrmann, Johannes and Norris, Graham J. and Andersen, Christian Kraglund and M{\"u}ller, Markus and Blais, Alexandre and Eichler, Christopher and Wallraff, Andreas},
  journal={Nature},
  volume={605},
  number={7911},
  pages={669--674},
  year={2022},
  publisher={Nature Publishing Group},
  doi={10.1038/s41586-022-04566-8}
}

@article{zhao2022realization,
  title={Realization of an error-correcting surface code with superconducting qubits},
  author={Zhao, Youwei and Ye, Yangsen and Huang, He-Liang and Zhang, Yiming and Wu, Dachao and Guan, Huijie and Zhu, Qingling and Wei, Zuolin and He, Tan and Cao, Sirui and others},
  journal={Physical Review Letters},
  volume={129},
  number={3},
  pages={030501},
  year={2022},
  publisher={American Physical Society},
  doi={10.1103/PhysRevLett.129.030501}
}

@article{google2023suppressing,
  title={Suppressing quantum errors by scaling a surface code logical qubit},
  author={{Google Quantum AI}},
  journal={Nature},
  volume={614},
  number={7949},
  pages={676--681},
  year={2023},
  publisher={Nature Publishing Group},
  doi={10.1038/s41586-022-05434-1}
}

@article{google2025quantum,
  title={Quantum error correction below the surface code threshold},
  author={{Google Quantum AI and Collaborators}},
  journal={Nature},
  volume={638},
  number={8052},
  pages={920--926},
  year={2025},
  publisher={Nature Publishing Group},
  doi={10.1038/s41586-024-08449-y}
}

@article{he2025experimental,
  title={Experimental quantum error correction below the surface code threshold via all-microwave leakage suppression},
  author={He, Tan and Lin, Weiping and Wang, Rui and Li, Yuan and Bei, Jiahao and Cai, Jianbin and Cao, Sirui and Chen, Danning and Chen, Kefu and Chen, Xiawei and others},
  journal={Physical Review Letters},
  volume={135},
  number={26},
  pages={260601},
  year={2025},
  publisher={American Physical Society},
  doi={10.1103/rqkg-dw31}
}

@article{vezvaee2026surface,
  title={Surface code scaling on heavy-hex superconducting quantum processors},
  author={Vezvaee, Arian and Benito, Cesar and Morford-Oberst, Mario and Bermudez, Alejandro and Lidar, Daniel A.},
  journal={Nature Communications},
  volume={17},
  number={1},
  pages={9201},
  year={2026},
  publisher={Nature Publishing Group},
  doi={10.1038/s41467-026-76090-6}
}

@article{fowler2010surface,
  title={Surface code quantum communication},
  author={Fowler, Austin G and Wang, David S and Hill, Charles D and Ladd, Thaddeus D and Van Meter, Rodney and Hollenberg, Lloyd CL},
  journal={Physical review letters},
  volume={104},
  number={18},
  pages={180503},
  year={2010},
  publisher={APS}
}

@article{ramette2024fault,
  title={Fault-tolerant connection of error-corrected qubits with noisy links},
  author={Ramette, Joshua and Sinclair, Josiah and Breuckmann, Nikolas P and Vuleti{\'c}, Vladan},
  journal={npj Quantum Information},
  volume={10},
  number={1},
  pages={58},
  year={2024},
  publisher={Nature Publishing Group UK, London}
}

@article{marton2025lattice,
  title={Lattice surgery-based logical state teleportation via noisy links},
  author={M{\'a}rton, {\'A}ron and Colmenarez, Luis and B{\"o}deker, Lukas and M{\"u}ller, Markus},
  journal={Physical Review Research},
  volume={7},
  number={3},
  pages={033238},
  year={2025},
  publisher={APS}
}

@misc{github,
  author       = {Yuga Hirai},
  title        = {{inter\_module\_surface\_code\_communication}: {Stim} circuits, and generation codes.},
  howpublished = {GitHub repository, \url{https://github.com/yugahirai/inter_module_surface_code_communication}},
  year         = {2026}
}

@article{hillmann2026distance,
  title={Distance-preserving surface code lattice surgery with $ d $ intermodule Bell pairs},
  author={Hillmann, Timo and Haug, Trond Hjerpekj{\o}n},
  journal={arXiv preprint arXiv:2612.14126},
  year={2026}
}

@article{thakur2026syndrome,
  title={A Syndrome-Extraction Framework for Distributed Lattice Surgery on Arbitrary Rotated Surface-Code Layouts},
  author={Thakur, Pritesh and Dilley, Daniel and Saleem, Zain},
  journal={arXiv preprint arXiv:2609.26736},
  year={2026}
}

@article{schmidt2026resource,
  title={Resource-adaptive distributed fault tolerance with very noisy Bell pairs},
  author={Schmidt, Moritz and Moureau, Martin and Rodatz, Benjamin and Po{\'o}r, Boldizs{\'a}r and Mounzer, Elie and Grans-Samuelsson, Linnea},
  journal={arXiv preprint arXiv:2609.03048},
  year={2026}
}

@article{magnard2020microwave,
  title={Microwave quantum link between superconducting circuits housed in spatially separated cryogenic systems},
  author={Magnard, Paul and Storz, Simon and Kurpiers, Philipp and Sch{\"a}r, Josua and Marxer, Fabian and L{\"u}tolf, Janis and Besse, Jean-Claude and Gabureac, Mihai and Reuer, Kevin and Akin, Abdulkadir and others},
  journal={arXiv preprint arXiv:2008.01642},
  year={2020}
}

@article{jacinto2026network,
  title={Network requirements for distributed quantum computation},
  author={Jacinto, Hugo and Gouzien, {\'E}lie and Sangouard, Nicolas},
  journal={Physical Review Research},
  volume={8},
  number={1},
  pages={013205},
  year={2026},
  publisher={APS}
}

@article{shalby2025optimized,
  title={Optimized noise-resilient surface code teleportation interfaces},
  author={Shalby, Mohamed A and Wang, Renyu and Sedov, Denis and Pryadko, Leonid P},
  journal={Physical Review A},
  volume={112},
  number={2},
  pages={L020403},
  year={2025},
  publisher={APS}
}

@article{field2024modular,
  author = {Field, Mark and Chen, Angela Q. and Scharmann, Ben and Sete, Eyob A. and Oruc, Feyza and Vu, Kim and Kosenko, Valentin and Mutus, Joshua Y. and Poletto, Stefano and Bestwick, Andrew},
  title = {Modular superconducting-qubit architecture with a multichip tunable coupler},
  journal = {Phys. Rev. Applied},
  volume = {21},
  pages = {054063},
  year = {2024},
  doi = {10.1103/PhysRevApplied.21.054063}
}

@article{norris2026performance,
  author = {Norris, Graham J. and Dalton, Kieran and Colao Zanuz, Dante and Rommens, Alexander and Flasby, Alexander and Bahrami Panah, Mohsen and Swiadek, Fran{\c{c}}ois and Scarato, Colin and Hellings, Christoph and Besse, Jean-Claude and Wallraff, Andreas},
  title = {Performance characterization of a multi-module quantum processor with static inter-chip couplers},
  journal = {EPJ Quantum Technology},
  volume = {13},
  pages = {29},
  doi = {10.1140/epjqt/s40507-026-00469-z},
  year = {2026}
}

@article{wang2026implementation,
  author = {Wang, Shu-Ya and Wang, Dong-Sheng and Yu, Xiao-Han and Zhao, Bo and Wang, Wei-Long and Sun, Hui-Hui and Wang, Li-Xin and Liu, Fu-Dong and Qi, Xu-Yan and Shan, Zheng},
  title = {Implementation of high-fidelity two-qubit gates across separate superconducting quantum chips via a bus resonator},
  journal = {EPJ Quantum Technology},
  volume = {13},
  pages = {77},
  year = {2026},
  doi = {10.1140/epjqt/s40507-026-00527-6}
}

@article{chou2018deterministic,
  author = {Chou, Kevin S. and Blumoff, Jacob Z. and Wang, Christopher S. and Reinhold, Philip C. and Axline, Christopher J. and Gao, Yvonne Y. and Frunzio, L. and Devoret, M. H. and Jiang, Liang and Schoelkopf, R. J.},
  title = {Deterministic teleportation of a quantum gate between two logical qubits},
  journal = {Nature},
  volume = {561},
  pages = {368--373},
  doi = {10.1038/s41586-018-0470-y},
  year = {2018}
}

@article{burkhart2021error,
  author = {Burkhart, Luke D. and Teoh, James D. and Zhang, Yaxing and Axline, Christopher J. and Frunzio, Luigi and Devoret, M. H. and Jiang, Liang and Girvin, S. M. and Schoelkopf, R. J.},
  title = {Error-detected state transfer and entanglement in a superconducting quantum network},
  journal = {PRX Quantum},
  volume = {2},
  pages = {030321},
  doi = {10.1103/PRXQuantum.2.030321},
  year = {2021}
}

@article{niu2023low,
  author = {Niu, Jingjing and Zhang, Libo and Liu, Yang and Qiu, Jiawei and Huang, Wenhui and Huang, Jiaxiang and Jia, Hao and Liu, Jiawei and Tao, Ziyu and Wei, Weiwei and Zhou, Yuxuan and Zou, Wanjing and Chen, Yuanzhen and Deng, Xiaowei and Deng, Xiuhao and Hu, Changkang and Hu, Ling and Li, Jian and Tan, Dian and Xu, Yuan and Yan, Fei and Yan, Tongxing and Liu, Song and Zhong, Youpeng and Cleland, Andrew N. and Yu, Dapeng},
  title = {Low-loss interconnects for modular superconducting quantum processors},
  journal = {Nature Electronics},
  volume = {6},
  pages = {235--241},
  year = {2023},
  doi = {10.1038/s41928-023-00925-z}
}

@article{song2025realization,
  author = {Song, Juan and Yang, Shuang and Liu, Pei and Zhang, Hui-Li and Xue, Guang-Ming and Mi, Zhen-Yu and Zhang, Wen-Gang and Yan, Fei and Jin, Yi-Rong and Yu, Hai-Feng},
  title = {Realization of high-fidelity perfect entanglers between remote superconducting quantum processors},
  journal = {Phys. Rev. Lett.},
  volume = {135},
  pages = {050603},
  doi = {10.1103/npr7-b7kq},
  year = {2025}
}

@article{heya2025randomized,
  author = {Heya, Kentaro and Phung, Timothy and Malekakhlagh, Moein and Steiner, Rachel and Turchetti, Marco and Shanks, William and Mamin, John and Lu, Wen-Sen and Kandel, Yadav Prasad and Sundaresan, Neereja and Orcutt, Jason},
  title = {Randomized benchmarking of a remote {CNOT} gate via a meter-scale microwave link},
  journal = {Phys. Rev. Lett.},
  volume = {135},
  pages = {200801},
  doi = {10.1103/xx24-r7q6},
  year = {2025}
}

@misc{sundaresan2026meter,
  author = {Sundaresan, Neereja M. and Cotaj, Nicholas and Kandel, Yadav Prasad and Lewandowski, Eric and Longton, Christian Robert and Martin, Yves and Nah, Jae-woong and Pooley, Kathryn and Sandberg, Martin and Scanlon, Michael and Xiong, Chi and Yanev, Emanuil Sashev and Abraham, David and Antony, Abhinandan and Arena, Vincent and Bornman, Nicholas and Dang, Khanh and Dial, Oliver and Guarino, Christopher and Haspil, Gabriel and Hertzberg, Jared and Heya, Kentaro and Kamlapurkar, Swetha and Karschner, Michael and Keefe, George and Liniger, Eric and Luo, Laura and McConkey, Thomas G. and Olson, David and Orcutt, Jason and Ovchinnikov, Dmitry and Phung, Timothy and Rajalingam, Sankeerth and Selvanayagam, Michael and Shanks, William and Shao, Dongbing and Shearrow, Abigail and Stabile, Adam and Stehlik, Jiri and Suttle, Joseph and Yau, Jeng-Bang and Zhang, Eric},
  title = {Meter-scale quantum interconnects between large quantum processors},
  eprint = {2610.29986},
  archivePrefix = {arXiv},
  url = {https://arxiv.org/abs/2610.29986},
  year = {2026}
}

@article{zhong2021deterministic,
  author = {Zhong, Youpeng and Chang, Hung-Shen and Bienfait, Audrey and Dumur, {\'E}tienne and Chou, Ming-Han and Conner, Christopher R. and Grebel, Joel and Povey, Rhys G. and Yan, Haoxiong and Schuster, David I. and Cleland, Andrew N.},
  title = {Deterministic multi-qubit entanglement in a quantum network},
  journal = {Nature},
  volume = {590},
  pages = {571--575},
  doi = {10.1038/s41586-021-03288-7},
  year = {2021}
}

@article{storz2023loophole,
  author = {Storz, Simon and Sch{\"a}r, Josua and Kulikov, Anatoly and Magnard, Paul and Kurpiers, Philipp and L{\"u}tolf, Janis and Walter, Theo and Copetudo, Adrian and Reuer, Kevin and Akin, Abdulkadir and Besse, Jean-Claude and Gabureac, Mihai and Norris, Graham J. and Rosario, Andr{\'e}s and Martin, Ferran and Martinez, Jos{\'e} and Amaya, Waldimar and Mitchell, Morgan W. and Abell{\'a}n, Carlos and Bancal, Jean-Daniel and Sangouard, Nicolas and Royer, Baptiste and Blais, Alexandre and Wallraff, Andreas},
  title = {Loophole-free {Bell} inequality violation with superconducting circuits},
  journal = {Nature},
  volume = {617},
  pages = {265--270},
  doi = {10.1038/s41586-023-05885-0},
  year = {2023}
}

@article{qiu2025deterministic,
  author = {Qiu, Jiawei and Liu, Yang and Hu, Ling and Wu, Yukai and Niu, Jingjing and Zhang, Libo and Huang, Wenhui and Chen, Yuanzhen and Li, Jian and Liu, Song and Zhong, Youpeng and Duan, Luming and Yu, Dapeng},
  title = {Deterministic quantum state and gate teleportation between distant superconducting chips},
  journal = {Science Bulletin},
  volume = {70},
  pages = {351--358},
  doi = {10.1016/j.scib.2024.11.047},
  year = {2025}
}

\end{document}